\documentclass[letterpaper,journal]{IEEEtran}
\usepackage{amsmath,amssymb,amsfonts,mathtools,bm}
\usepackage{graphicx,cite,url,xcolor,needspace,setspace,tikz}
\usepackage{soul}
\usepackage{colortbl,multirow}
\usepackage{algorithmic}
\newcounter{paperalgorithm}
\usepackage{flafter,placeins,balance,afterpage}
\makeatletter
\let\pairOriginalA\@dbflt
\let\pairOriginalB\@addtodblcol
\let\pairOriginalC\@addtocurcol
\let\pairOriginalD\@addtotoporbot
\let\pairOriginalE\@addtobot
\let\pairOriginalF\@doclearpage
\let\pairOriginalG\@combinedblfloats
\makeatother
\usepackage{stfloats}
\makeatletter
\let\pairEnabledA\@dbflt
\let\@dbflt\pairOriginalA
\let\pairEnabledB\@addtodblcol
\let\@addtodblcol\pairOriginalB
\let\pairEnabledC\@addtocurcol
\let\@addtocurcol\pairOriginalC
\let\pairEnabledD\@addtotoporbot
\let\@addtotoporbot\pairOriginalD
\let\pairEnabledE\@addtobot
\let\@addtobot\pairOriginalE
\let\pairEnabledF\@doclearpage
\let\@doclearpage\pairOriginalF
\let\pairEnabledG\@combinedblfloats
\let\@combinedblfloats\pairOriginalG
\newcommand{\enablePairedBottomFigures}{\let\@dbflt\pairEnabledA\let\@addtodblcol\pairEnabledB\let\@addtocurcol\pairEnabledC\let\@addtotoporbot\pairEnabledD\let\@addtobot\pairEnabledE\let\@doclearpage\pairEnabledF\let\@combinedblfloats\pairEnabledG}
\makeatother

\newcommand{\revisiongreenformula}[1]{{\displaystyle #1}}
\newsavebox{\revisionformulabox}
\newcommand{\revisionformula}[1]{{\displaystyle #1}}
\usepackage[hidelinks]{hyperref}
\newtheorem{lemma}{Lemma}
\newtheorem{proposition}{Proposition}
\newcommand{\CN}{\mathcal{CN}}
\newcommand{\E}{\mathbb{E}}
\newcommand{\Prob}{\Pr}
\newcommand{\dd}{\mathrm{d}}
\newcommand{\jj}{\mathrm{j}}

\newcommand{\GL}{\mathrm{GL}}
\newcommand{\GH}{\mathrm{GH}}

\newcommand{\epr}{\mathrm{EPR}}
\newcommand{\Qapprox}{\widetilde Q_1}

\newcommand{\sTwoPara}[1]{\par\indent #1}
\newcommand{\sTwoMath}[1]{\revisionformula{#1}}

\newcommand{\pendingoldmath}[1]{\mbox{$\displaystyle #1$}}

\newcounter{eqAqSaved}
\newcounter{eqResultsSaved}
\newcounter{eqEprResultsSaved}
\newcounter{eqS2BlockSaved}
\newcounter{eqS2SumSaved}

\newcounter{eqFinalEprSaved}
\newcounter{eqNonDesignatedSaved}


\usepackage{booktabs,array}
\begin{document}
\raggedbottom
\thinmuskip=2mu
\medmuskip=3mu
\thickmuskip=4mu
\setlength{\abovedisplayskip}{2pt}
\setlength{\belowdisplayskip}{2pt}
\setlength{\abovedisplayshortskip}{2pt}
\setlength{\belowdisplayshortskip}{2pt}

\frenchspacing
\setlength{\parskip}{0.3pt}
\setlength{\jot}{0pt}
\setlength{\floatsep}{4pt plus 2pt minus 1pt}
\setlength{\textfloatsep}{6pt plus 2pt minus 2pt}
\setlength{\intextsep}{6pt}
\setlength{\abovecaptionskip}{3pt}
\predisplaypenalty=10000
\makeatletter
\def\section{\@startsection{section}{1}{\z@}{1.2ex}{0.6ex}{\normalfont\normalsize\centering\scshape}}
\def\subsection{\@startsection{subsection}{2}{\z@}{1.2ex}{0.6ex}{\normalfont\normalsize\itshape}}
\makeatother

\title{{Outage Analysis of Dual-Side Fluid Antenna Multiple Access}}
\author{Xiangyang Wang, Yizhe Zhao,~\IEEEmembership{Member,~IEEE}, Halvin Yang,~\IEEEmembership{Member,~IEEE}, Ioannis Krikidis,~\IEEEmembership{Fellow,~IEEE}%
\thanks{Xiangyang Wang and Yizhe Zhao are with the School of Information and Communication Engineering, University of Electronic Science and Technology of China, Chengdu 611731, China (e-mail: xywang0931@std.uestc.edu.cn; yzzhao@uestc.edu.cn).}%
\thanks{Halvin Yang is with the Department of Electrical and Electronic Engineering, Imperial College London, London SW7 2AZ, U.K. (e-mail: halvin.yang@imperial.ac.uk).}%
\thanks{Ioannis Krikidis is with the Department of Electrical and Computer Engineering, University of Cyprus, Nicosia 1678, Cyprus (e-mail: krikidis.ioannis@ucy.ac.cy).}}
\IEEEaftertitletext{\vspace{-10pt}}
\maketitle
\begin{abstract}
Fluid antenna multiple access (FAMA) allows multiple {receivers} to share the same time-frequency resources through port selection. By switching among receive ports, each {receiver} can select a position where cochannel interference is weak relative to the desired signal. {This paper investigates a dual-side FAMA-assisted multiuser system in which both the remote radio heads (RRHs) and the receivers are equipped with fluid antennas. Two different port selection strategies are proposed: desired-link-based selection and coordinated selection. The former maximizes each receiver's desired-channel power without considering cochannel interference, whereas the latter jointly selects the RRH transmit ports and a designated receiver's receive port to maximize that receiver's }{{signal-to-interference-and-noise ratio (SINR)}}{.} Outage probabilities (OPs) of all the {receivers} are then obtained for {both strategies}. {To simplify outage evaluation, we develop an energy-preserving rank-one approximation that reduces the outer integration dimension from $2\min(J,L)+1$ to $1$ per block pair under desired-link-based selection, and from $2M(N_{\mathrm t}+B_{\mathrm t})$ to $MB_{\mathrm t}$ per receive block under coordinated selection.} {Numerical results are presented to evaluate the performance of the dual-side FAMA-assisted communication system. Compared with desired-link-based selection, coordinated port selection lowers the designated {receiver}'s OP but increases those of the non-designated {receivers}.}
\end{abstract}
\section{Introduction}
\vspace{3pt}
\subsection{Background}
With the growing demand for mobile data services and the increasing number of connected devices, sixth-generation (6G) networks will need to provide higher data rates and support massive connectivity over limited radio spectrum~\cite{New2025Tutorial,Zhao2026RASurvey}. Multiple-input multiple-output (MIMO) systems exploit spatial diversity and spatial multiplexing to improve communication reliability and spectral efficiency~\cite{Shojaeifard2022MIMO}. Multiuser MIMO further increases network capacity by allowing multiple users to share the same time-frequency resources. Massive MIMO uses a large number of base-station antennas to serve multiple users simultaneously. The additional spatial degrees of freedom allow multiuser interference to be suppressed using simple linear processing, improving spectral efficiency~\cite{Shojaeifard2022MIMO}. Conventional antenna arrays typically use antenna spacing of about half a wavelength to reduce spatial correlation~\cite{Wong2021FAS}. {In mobile devices, however, the space required for multiple antennas limits the deployment of multiantenna systems. The hardware cost and power consumption of additional radio-frequency (RF) chains impose further constraints}~\cite{Lin2025PS}.

Fluid antenna systems (FAS) exploit spatial diversity by {switching the effective radiating position} within a small space~\cite{Wong2023Prelim}. A single-antenna FAS uses one RF chain and switches among predefined positions, known as ports~\cite{Wong2021FAS}. Port switching has been demonstrated in hardware using reconfigurable pixels and surface-wave antennas~\cite{Zhang2024Pixel,Shen2024Surface}. These ports can be distributed along a line or across a two-dimensional surface, allowing the antenna to sample the channel within the available aperture~\cite{Ramirez2024Block}. In a multipath environment, the received signal varies with position as the phases of the arriving waves change. The fading envelope can change sharply near a deep null, even over a small fraction of a wavelength~\cite{Wong2021FAS}. A small displacement can therefore move the antenna out of a deep fade, providing spatial diversity even when neighboring ports are strongly correlated~\cite{Wong2021FAS,New2024Insights}. {A single-antenna FAS exploits spatial diversity within a small aperture using one RF chain. Under the fading model in}~\cite{Shojaeifard2022MIMO}{, meeting a sufficient port-count condition gives a lower OP than an $L$-branch maximal-ratio combining (MRC) receiver with independent branches and $L$ RF chains.} {This outage comparison illustrates receive-diversity benefits with fewer RF chains and less RF hardware.}

In multiuser communications, fluid antenna multiple access (FAMA) allows users to share the same time-frequency resources through receive port selection~\cite{Wong2022FAMA}. {Under independent link fading,} the desired and interfering signals have independent fading envelopes, so a deep interference fade need not coincide with a desired signal fade~\cite{Shojaeifard2022MIMO}. By switching to a port where interference undergoes a deep fade, each receiver can improve its signal-to-interference ratio (SIR)~\cite{Wong2022FAMA}. Two FAMA schemes have been proposed: fast FAMA and slow FAMA. Fast FAMA switches ports on a symbol-by-symbol basis to maximize the instantaneous SIR~\cite{Wong2023Fast}. The transmitted symbols affect how the interfering signals combine and can produce nulls in the aggregate interference~\cite{Wong2023Fast,Wong2023SlowFAMA}. Finding the best port for each symbol requires observations across many ports, making fast FAMA difficult to implement. Slow FAMA selects the port with the highest SIR based on the channel gains~\cite{Wong2023SlowFAMA}. The selected port is updated only when the fading channel changes, reducing the required switching rate~\cite{Wong2023SlowFAMA,Lin2025PS}. {Interference suppression in slow FAMA relies on simultaneous deep interference fades at the same port}~\cite{Wong2023SlowFAMA}.

In FAMA, closely spaced ports experience correlated fading, which limits the gains obtained by adding ports within a fixed aperture~\cite{Ramirez2024Block}. As more users share the same time-frequency resources, aggregate interference increases, reducing the received SIR~\cite{Wong2023SlowFAMA}. The outage probability (OP) depends on the joint statistics of the desired and interfering channels across the candidate ports~\cite{Xu2024Revisiting,Wong2023SlowFAMA}. Outage analysis quantifies the reliability of FAMA and allows different port-selection schemes to be compared under correlated fading~\cite{Wong2023SlowFAMA,Lin2025PS}.

\subsection{Related Work}
{Single-user FAS studies derived OP expressions under correlated Rayleigh fading}~\cite{Wong2021FAS}{, linked diversity and port requirements to aperture}~\cite{New2024Insights}{, and analyzed linear-layout OP and ergodic capacity}~\cite{Zhao2025Insights}{. Spatial correlation models used an aperture-dependent common parameter}~\cite{Wong2022Correlation}{ or a two-stage Jakes approximation}~\cite{Khammassi2023Approx}{. Moreover, copulas modeled arbitrary fading}~\cite{Ghadi2023Copula}{. Gaussian copulas with Jakes' correlation yielded OP and delay-outage expressions}~\cite{Ghadi2024Gaussian}{, while correlated Nakagami-$m$ models yielded closed-form OP approximations}~\cite{Vega2024Simple}{. At both ends, MIMO-FAS analysis characterized diversity--multiplexing tradeoffs and $q$-outage capacity with multiple active ports}~\cite{New2024MIMOFAS}{. Krikidis et al.}~\cite{Krikidis2024Selection}{ used heuristic transmit/receive antenna selection to maximize point-to-point MIMO signal-to-noise ratio (SNR) or capacity. With one active port per end, dual-end FAS analysis derived OP expressions and diversity order under correlated Rayleigh fading}~\cite{Huangfu2026Dual}{.}

{Early FAMA studies characterized OP, network outage capacity and multiplexing gain}~\cite{Wong2022FAMA}{. Extensions addressed threshold-dependent fast-FAMA outage rates}~\cite{Wong2023OutageRate}{ and slow-FAMA OP and multiplexing bounds}~\cite{Wong2023SlowFAMA}{. Slow-FAMA analysis further incorporated noise}~\cite{Yang2023Quadrature}{ and yielded closed-form approximations with port-count estimates}~\cite{Vega2025Slow}{. These studies used simplified spatial correlation models}~\cite{Wong2022FAMA,Wong2023SlowFAMA}{. Accounting for joint desired/interference correlation yielded two-user OP bounds and approximations}~\cite{Xu2024Revisiting}{. Block-correlation models supported linear and planar layouts, capturing performance saturation with increasing port density}~\cite{Ramirez2024Block}{. Beyond Rayleigh fading, Nakagami-$m$ analyses derived slow-FAMA OP and multiplexing bounds with and without noise}~\cite{Moura2025Slow}{. Block-correlated models further covered slow and fast FAMA and multiplexing gains with opportunistic scheduling}~\cite{Moura2025Block}{.}

{FAMA studies also covered scheduling, multiantenna transmission, and data and energy transfer. Opportunistic FAMA combined receive-port selection and scheduling, yielding multiplexing-gain expressions and user-pool-size bounds}~\cite{Wong2023Opportunistic}{. For multiple-input single-output (MISO) downlinks, maximum ratio transmission or zero-forcing precoding yielded port-wise SIR statistics, correlation and receive-selection OP bounds}~\cite{Papazafeiropoulos2026MISO}{. Beyond data transmission, time-switching and power-splitting studies derived data and energy OPs}~\cite{Lin2024TS,Lin2025PS}{. The latter compared selection based on the signal-to-interference-and-noise ratio (SINR) or harvested power}~\cite{Lin2025PS}{. Block-correlated analyses of wireless powered networks derived downlink/uplink OPs for selection by downlink SIR, harvested power, uplink SNR and uplink channel gain}~\cite{Lin2025WPCN}{.}

\subsection{Motivation and Contributions}
{The FAMA outage analyses in}~\cite{Wong2023SlowFAMA,Lin2025PS,Lin2025WPCN} {consider fixed transmit antennas and FAS receivers. Receivers select ports, and the analysis accounts for spatial correlation of the desired and interfering channels}~\cite{Xu2024Revisiting,Ramirez2024Block}{. Joint transmit and receive port selection has also been studied for single-user FAS}~\cite{Huangfu2026Dual}{. However, these analyses do not address dual-side FAMA outage performance, where multiple links share radio resources and select ports at both ends. Extending these analyses to dual-side FAMA requires addressing two differences:}

\begin{itemize}
\item {Single-side FAMA selects receive ports with fixed transmit antennas. Its receive-only analyses characterize joint channel statistics across receive ports. In contrast, dual-side FAMA also controls the desired signal and cochannel interference through transmit-port selection. Its outage analysis requires joint statistics across transmit--receive port pairs with spatial correlation at both ends.}
\item {Single-user dual-end analyses characterize one link's maximum desired-channel power gain. In multiuser dual-side FAMA, each transmitter's port choice affects both its intended receiver and other cochannel receivers. Multiuser FAMA therefore requires joint statistics of the desired and interference powers after port selection, beyond the maximum desired-channel power characterized by single-user analyses.}
\end{itemize}
{To assess the effect of accounting for cochannel interference in port selection, we compare two strategies: desired-link-based selection, which maximizes each receiver's desired-channel power, and coordinated selection, which maximizes a designated receiver's} {{SINR}}{. Under coordinated selection, the other receivers are termed non-designated receivers. We derive the OPs under a common block-correlated channel model. The main contributions are:}
\begin{itemize}
\item {We derive the OP of dual-side FAMA under desired-link-based selection, accounting for spatial correlation at both ends and cochannel interference. The analysis characterizes the maximum desired-channel power and establishes equal OPs for statistically symmetric receivers under a common SIR threshold.}
\item {We derive designated- and non-designated-receiver OPs under coordinated selection. The designated-receiver analysis captures the maximum desired-channel power, minimum interference-channel powers, and their dependence across receive ports. The non-designated-receiver OP follows from receive-port selection in}~\cite{Ramirez2024Block}{.}
\item {We propose an energy-preserving rank-one (EPR) approximation that reduces the integration dimension while preserving average channel power and transmit-port correlation at each receive port. We quantify its normalized cross-covariance error, establish consistency in the fully correlated limit, and derive OP integrals and finite sums.}
\item {Numerical results compare analytical and simulated OPs and assess the effects of port layouts, port counts, and the number of RRH--receiver pairs. For the configurations considered, planar layouts outperform linear layouts. Compared with desired-link-based selection, coordination improves designated-receiver outage performance at the expense of non-designated receivers.}
\end{itemize}

\par\indent The remainder is organized as follows. Section II describes the system model. Section III analyzes outage under both selection strategies and the EPR approximation. Sections IV and V present numerical results and conclusions, respectively.

\setstretch{1}
\section{System Model}
\label{sec:system}

\begin{figure}[!t]
\centering
\includegraphics[width=0.95\linewidth]{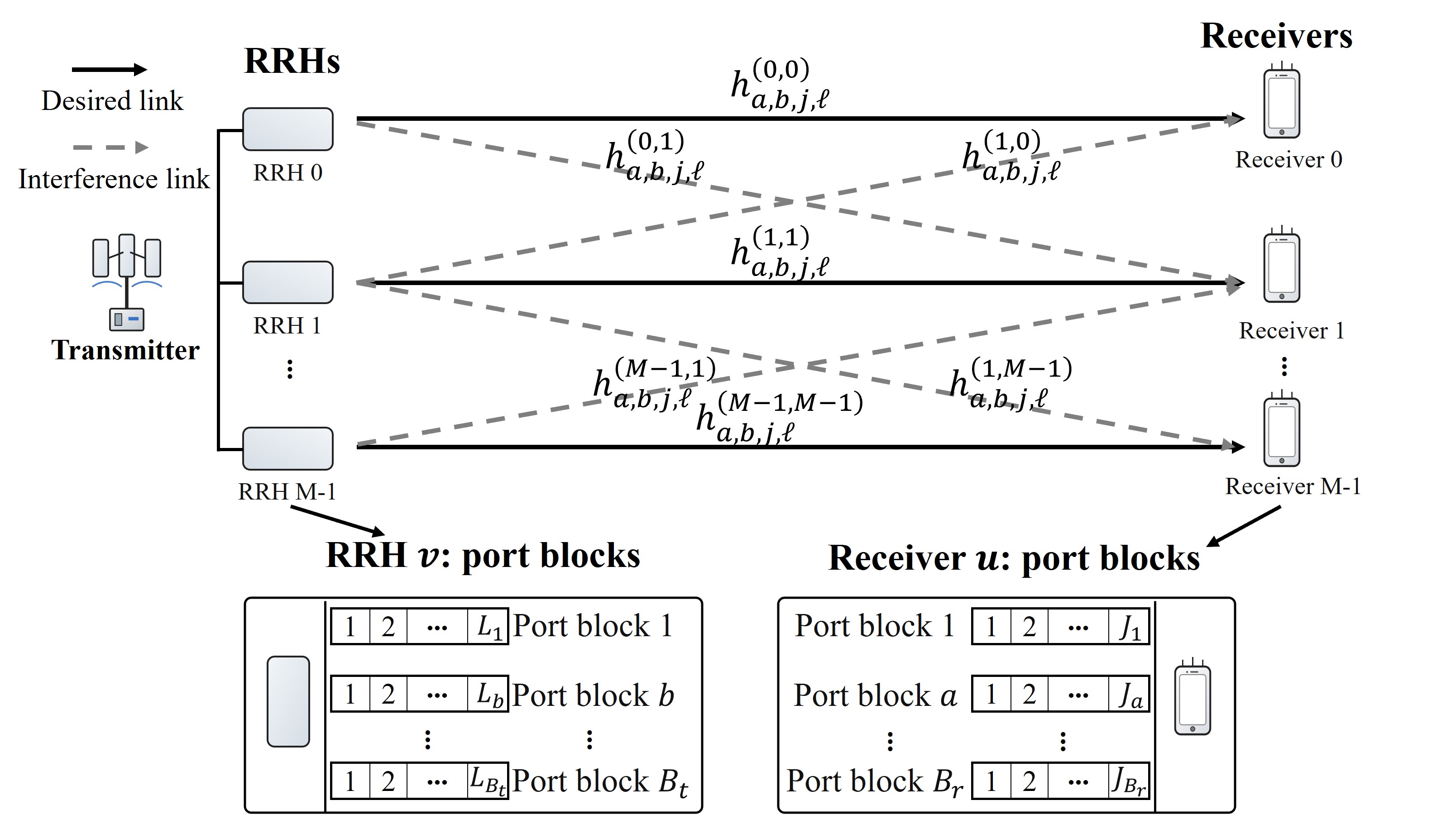}
\caption{System model for the dual-side FAMA system with selectable transmit and receive ports. The available ports at each transceiver are partitioned into spatial correlation blocks.}
\label{fig:system_model}
\end{figure}

{We consider a dual-side FAMA system in which a transmitter serves $M$ receivers through $M$ remote radio heads (RRHs), as illustrated in Fig.~\ref{fig:system_model}. {For analytical tractability, we assume that each RRH is equipped with an FAS with $N_{\mathrm t}$ candidate ports and each receiver is equipped with an FAS with $N_{\mathrm r}$ candidate ports.} {As in the cellular downlink in}~\cite{Skouroumounis2023FA}{, each RRH serves one receiver at a time. RRH $v$ transmits a single data stream to receiver $u=v$, $v=0,\ldots,M-1$, without joint precoding across RRHs. All RRH--receiver pairs use the same frequency band, so each receiver experiences interference from the other $M-1$ RRHs. Slow FAMA activates one port at each end using perfect channel state information (CSI). Channels remain constant throughout selection and transmission, with training and switching delays neglected.} Channels between distinct RRH--receiver pairs are independent, whereas the channel coefficients within each link are spatially correlated.}

\subsection{Channel Model}
{{We adopt the block-correlation model in}~\cite{Ramirez2024Block}{ to characterize spatial correlation at both the transmit and receive ends. For densely spaced ports within a fixed aperture, each end's correlation matrix is determined by the port coordinates and spatial correlation function. A block-diagonal approximation represents its few dominant eigenvalues and simplifies channel analysis. The number of eigenvalues above a prescribed threshold sets the block count, while Algorithm 1 in}~\cite{Ramirez2024Block}{ adjusts block sizes to approximate the retained eigenvalues. Within-block correlation is constant, and distinct blocks are independent. We denote the transmit and receive block counts by $B_{\mathrm t}$ and $B_{\mathrm r}$, with $L_b$ ports in transmit block $b$ and $J_a$ ports in receive block $a$. The corresponding within-block correlation coefficients are $\rho_{\mathrm t}$ and $\rho_{\mathrm r}$, with $0<\rho_{\mathrm t},\rho_{\mathrm r}<1$.}}

{{With this block structure, let $h_{a,b,j,\ell}^{(v,u)}$ denote the channel coefficient from port $\ell$ in transmit block $b$ of RRH $v$ to port $j$ in receive block $a$ of receiver $u$, where $v,u=0,\ldots,M-1$. The links with $v=u$ are desired links, and those with $v\ne u$ are interference links. Incorporating the block correlation at both ends, the channel coefficient can be expressed as}}
{
\begin{IEEEeqnarray}{rCl}
h_{a,b,j,\ell}^{(v,{u})}
&=&{\sqrt{\rho_{\mathrm t}\rho_{\mathrm r}}}\,G_{a,b}^{(v,{u})}
+{\sqrt{\rho_{\mathrm t}(1-\rho_{\mathrm r})}}\,R_{a,b,j}^{(v,{u})}{}\nonumber
\\&&{}+{\sqrt{\rho_{\mathrm r}(1-\rho_{\mathrm t})}}\,T_{a,b,\ell}^{(v,{u})}\nonumber
\\&&{}+{\sqrt{(1-\rho_{\mathrm t})(1-\rho_{\mathrm r})}}\,W_{a,b,j,\ell}^{(v,{u})},
\label{eq:full_channel}
\end{IEEEeqnarray}
}
where $G_{a,b}^{(v,{u})}$, $R_{a,b,j}^{(v,{u})}$, $T_{a,b,\ell}^{(v,{u})}$, and $W_{a,b,j,\ell}^{(v,{u})}$ are independent $\CN(0,1)$ variables. The term $G_{a,b}^{(v,{u})}$ is shared by all port pairs in block pair $(a,b)$; $R_{a,b,j}^{(v,{u})}$ and $T_{a,b,\ell}^{(v,{u})}$ are shared by port pairs having the same receive and transmit port, respectively; and $W_{a,b,j,\ell}^{(v,{u})}$ is specific to each port pair. {Thus,}
{
\begin{align}
\E|h_{a,b,j,\ell}^{(v,{u})}|^2&=1,\notag\\
\E[h_{a,b,j,\ell}^{(v,{u})}h_{a,b,j,m}^{(v,{u})*}]&={\rho_{\mathrm t}},\quad \ell\neq m,\notag\\
\E[h_{a,b,j,\ell}^{(v,{u})}h_{a,b,p,\ell}^{(v,{u})*}]&={\rho_{\mathrm r}},\quad j\neq p,\notag\\
\E[h_{a,b,j,\ell}^{(v,{u})}h_{a,b,p,m}^{(v,{u})*}]&={\rho_{\mathrm t}\rho_{\mathrm r}},\quad j\neq p,~\ell\neq m.
\label{eq:common_correlations}
\end{align}
}
{From~\eqref{eq:full_channel}, $h_{a,b,j,\ell}^{(v,{u})}\sim\CN(0,1)$. Within a given block pair, the correlation between channel coefficients is $\rho_{\mathrm t}$ for different transmit ports and the same receive port, and $\rho_{\mathrm r}$ for different receive ports and the same transmit port. {When both ports differ, their channel correlation is $\rho_{\mathrm t}\rho_{\mathrm r}$, as given in~\mbox{\eqref{eq:common_correlations}}.}}
\subsection{Received Signal Model}
{If {receiver} $u$ activates port $j$ in receive block $a$, and RRH $v$ activates port $\ell_v$ in transmit block $b_v$, the received signal is}
\begin{equation}
\mbox{$\displaystyle
\begin{aligned}
y_{u,a,j}={}&\sqrt{P_ud_{u,u}^{-\alpha}}\,h_{a,b_u,j,\ell_u}^{(u,u)}x_u\\
&+\sum_{\substack{v=0\\v\ne u}}^{M-1}\sqrt{P_vd_{v,u}^{-\alpha}}\,h_{a,b_v,j,\ell_v}^{(v,u)}x_v+z_{u,a,j},
\end{aligned}
$}
\label{eq:received_signal}
\end{equation}
{where $P_v$ is the transmit power of RRH $v$, $d_{v,u}$ is its distance to receiver $u$, and $\alpha$ is the path-loss exponent. The transmitted symbols $x_v$ are independent and zero-mean, with $\mathbb{E}[|x_v|^2]=1$, and $z_{u,a,j}$ is additive receiver noise }{{with average power $\sigma_{z,u}^{2}$ at each receive port}}{. We assume equally powered RRHs at the same base-station site. Receiver distances much larger than the RRH spacing justify approximately equal path losses to each receiver}~\cite{Lin2025PS}{. Hence, $P_vd_{v,u}^{-\alpha}$ is constant over $v$ for each $u$, following the equal-average-received-power model in}~\cite[Sec.~IV]{Ramirez2024Block}{. For a given channel realization, we average the desired-signal and interference powers over the transmitted symbols. }{{Normalizing by the common received-power factor gives the receive signal-to-interference-and-noise ratio (SINR) at port $j$ in block $a$ of receiver $u$ as}}
{\begin{equation}
\mbox{$\displaystyle
\Gamma_{u,a,j}=\frac{|h_{a,b_u,j,\ell_u}^{(u,u)}|^2}
{\sum_{\substack{v=0\\v\ne u}}^{M-1}|h_{a,b_v,j,\ell_v}^{(v,u)}|^2+\frac{\sigma_{z,u}^{2}}{P_ud_{u,u}^{-\alpha}}}.
$}
\label{eq:port_sir}
\end{equation}}
{{For a common SINR threshold $\gamma>0$, receiver $u$ is in outage when its selected SINR falls below $\gamma$.}}

\section{Outage Performance Analysis of the Dual-Side FAMA System}
\makeatletter
\def\section{\@startsection{section}{1}{\z@}{1.2ex}{0.6ex}{\normalfont\normalsize\centering\scshape}}
\def\subsection{\@startsection{subsection}{2}{\z@}{1.2ex}{0.6ex}{\normalfont\normalsize\itshape}}
\makeatother
\thinmuskip=2mu
\medmuskip=3mu
\thickmuskip=4mu
\setstretch{1}
\setlength{\abovedisplayskip}{1pt}
\setlength{\belowdisplayskip}{1pt}
\setlength{\abovedisplayshortskip}{1pt}
\setlength{\belowdisplayshortskip}{1pt}

\label{sec:analysis}
In this section, we analyze dual-side FAMA OPs under desired-link-based and coordinated port selection and use the EPR approximation to derive semi-closed-form expressions.

\setlength{\abovedisplayskip}{1pt}
\setlength{\belowdisplayskip}{1pt}
\setlength{\abovedisplayshortskip}{1pt}
\setlength{\belowdisplayshortskip}{1pt}
\setstretch{1}
\setlength{\parskip}{0.3pt}
\subsection{Port Selection Strategies}\label{sec:selection}
{In the dual-side FAMA system, transmit and receive port selection determines the channel power gains of both the desired and interference links. Each RRH's transmit-port selection affects its intended receiver as well as other cochannel receivers. Hence, improving one receiver’s desired-channel gain may increase interference at another, making joint outage optimization across receivers difficult. To account for fairness among receivers and the performance of a designated receiver, we propose two typical port-selection strategies, namely desired-link-based selection and coordinated port selection, respectively.}
\subsubsection{Desired-Link-Based Selection}
{Each RRH--receiver pair independently maximizes its desired-channel power gain using only desired-link CSI, with $O(MN_{\mathrm t}N_{\mathrm r})$ total search complexity across all $M$ pairs. The selected ports for pair $u$ are}
{
\begingroup%
\setlength{\abovedisplayskip}{1.5pt}%
\setlength{\abovedisplayshortskip}{1.5pt}%
\setlength{\belowdisplayskip}{0.5pt}%
\setlength{\belowdisplayshortskip}{0.5pt}%
\begin{equation}
\begin{aligned}
&(a^{\star(u)},j^{\star(u)},b^{\star(u)},\ell^{\star(u)})
=\arg\max_{a,j,b,\ell}|h_{a,b,j,\ell}^{(u,u)}|^2,
\\&\qquad u=0,\ldots,M-1.
\end{aligned}
\label{eq:s1_selection}
\end{equation}
\endgroup
}
For receiver $u$, the maximum desired-channel power gain is
\begingroup%
\setlength{\belowdisplayskip}{2.5pt}%
\setlength{\belowdisplayshortskip}{2.5pt}%
\begingroup%
\setlength{\abovedisplayskip}{1.25pt}%
\setlength{\abovedisplayshortskip}{1.25pt}%
\setlength{\belowdisplayskip}{2.25pt}%
\setlength{\belowdisplayshortskip}{2.25pt}%
\begin{equation}
\mbox{$\displaystyle
S_{\max}^{(u)}=\max_{a,j,b,\ell}|h_{a,b,j,\ell}^{(u,u)}|^2,
\quad u=0,\ldots,M-1.
$}
\label{eq:desired_max}
\end{equation}
\endgroup
\endgroup
Each interfering RRH selects its transmit port based on its own desired link. The aggregate interference power at the selected receive port of receiver $u$ is
\begingroup%
\setlength{\abovedisplayskip}{0.4pt}%
\setlength{\abovedisplayshortskip}{0.4pt}%
\setlength{\belowdisplayskip}{1.6pt}%
\setlength{\belowdisplayshortskip}{1.6pt}%
\begin{equation}
\mbox{$\displaystyle
I_{\Sigma}^{(u)}=\sum_{\substack{v=0\\v\ne u}}^{M-1}
|h_{a^{\star(u)},b^{\star(v)},j^{\star(u)},\ell^{\star(v)}}^{(v,u)}|^2.
$}
\label{eq:s1_gamma_interference}
\end{equation}
\endgroup
{{When the interference remaining after port selection dominates receiver noise, we neglect noise in}~\eqref{eq:port_sir}{. The resulting receive SIR is}}
\begingroup%
\setlength{\abovedisplayskip}{0.3pt}%
\setlength{\abovedisplayshortskip}{0.3pt}%
\setlength{\belowdisplayskip}{1.7pt}%
\setlength{\belowdisplayshortskip}{1.7pt}%
\begin{equation}
\mbox{$\displaystyle
\Gamma_{\mathrm d}^{(u)}=\frac{S_{\max}^{(u)}}{I_{\Sigma}^{(u)}}.
$}
\label{eq:s1_sir}
\end{equation}
\endgroup
The corresponding OP is
\begingroup%
\setlength{\belowdisplayskip}{2.5pt}%
\setlength{\belowdisplayshortskip}{2.5pt}%
\begingroup%
\setlength{\abovedisplayskip}{1.45pt}%
\setlength{\abovedisplayshortskip}{1.45pt}%
\setlength{\belowdisplayskip}{2.05pt}%
\setlength{\belowdisplayshortskip}{2.05pt}%
\begin{equation}
\mbox{$\displaystyle
P_{\mathrm d}^{(u)}(\gamma)
=\Prob\{\Gamma_{\mathrm d}^{(u)}<\gamma\}
=\Prob\{S_{\max}^{(u)}<\gamma I_{\Sigma}^{(u)}\}.
$}
\label{eq:s1_outage_def}
\end{equation}
\endgroup
\endgroup

\subsubsection{Coordinated Port Selection}
{Under coordinated port selection, the transmit ports of all RRHs and the receive port of a designated receiver $u$ are jointly selected to maximize its receive SINR. For each receive port, receiver $u$ separately finds the desired-channel maximum and interference-channel minima. Algorithm~}\ref{alg:coordination}{ requires $O(MN_{\mathrm t}N_{\mathrm r})$ operations overall.}
For fixed receive port \((a,j)\), the selected desired and interference-channel power gains are
\begingroup%
\setlength{\abovedisplayskip}{0.9pt}%
\setlength{\abovedisplayshortskip}{0.9pt}%
\setlength{\belowdisplayskip}{1.1pt}%
\setlength{\belowdisplayshortskip}{1.1pt}%
\begin{equation}
\mbox{$\displaystyle
\begin{aligned}
S_{a,j}^{(u)}&=\max_{b,\ell}|h^{(u,u)}_{a,b,j,\ell}|^2,\\
I_{a,j}^{(v,u)}&=\min_{b,\ell}|h^{(v,u)}_{a,b,j,\ell}|^2,
\quad v\ne u.
\end{aligned}
$}
\label{eq:s2_powers}
\end{equation}
\endgroup
{{Retaining receiver noise, the resulting SINR at the designated receiver $u$ is}}
\begingroup%
\setlength{\abovedisplayskip}{1pt}%
\setlength{\abovedisplayshortskip}{1pt}%
\setlength{\belowdisplayskip}{1pt}%
\setlength{\belowdisplayshortskip}{1pt}%
{\begin{equation}
\mbox{$\displaystyle
\Gamma_{\mathrm c}^{(u)}=\max_{a,j}
\frac{S_{a,j}^{(u)}}{\sum_{\substack{v=0\\v\ne u}}^{M-1}I_{a,j}^{(v,u)}+\frac{\sigma_{z,u}^{2}}{P_ud_{u,u}^{-\alpha}}}.
$}
\label{eq:s2_sir}
\end{equation}}
\endgroup
{The corresponding OP is}
\begingroup%
\setlength{\abovedisplayskip}{3.6pt}%
\setlength{\abovedisplayshortskip}{3.6pt}%
\setlength{\belowdisplayskip}{2.2pt}%
\setlength{\belowdisplayshortskip}{2.2pt}%
{\begin{equation}
\mbox{$\displaystyle
P_{\mathrm c}^{(u)}(\gamma)=\Pr\!\left(\Gamma_{\mathrm c}^{(u)}<\gamma\right).
$}
\label{eq:s2_event}
\end{equation}}
\endgroup
{With transmit ports fixed, each non-designated receiver uses incoming-link CSI to select its receive port for maximum SIR.}

\begin{figure}[!t]\noindent\begin{minipage}{\linewidth}
\small
\refstepcounter{paperalgorithm}\label{alg:coordination}
\hrule\vspace{2pt}
\textbf{{Algorithm}~\thepaperalgorithm\ {Coordinated port selection}}
\vspace{2pt}\hrule
\begin{algorithmic}[1]
\REQUIRE {Incoming-link CSI for all candidate port pairs at receiver $u$; normalized noise power $\sigma_{z,u}^{2}/(P_ud_{u,u}^{-\alpha})$.}
\ENSURE {Selected RRH transmit ports and receiver $u$'s receive port.}
\FOR{{each receive port $(a,j)$}}
\STATE {Evaluate}~\eqref{eq:s2_powers}{ and store the corresponding transmit-port indices.}
\STATE Compute the SINR at $(a,j)$ using the ratio inside the maximization in~\eqref{eq:s2_sir}.
\ENDFOR
\STATE {Select the receive port with the largest SINR.}
\STATE {Feed each RRH its stored transmit-port index for the selected receive port.}
\STATE {Activate the selected transmit and receive ports.}
\end{algorithmic}
\hrule
\end{minipage}\end{figure}

{{The subscripts} $\mathrm d$ {and} $\mathrm c$ {denote desired-link-based selection and coordinated selection, respectively.}}

\setlength{\abovedisplayskip}{2.5pt}
\setlength{\belowdisplayskip}{2.5pt}
\setlength{\abovedisplayshortskip}{2.5pt}
\setlength{\belowdisplayshortskip}{2.5pt}
\setlength{\parskip}{0.3pt}
\subsection{Outage Probability With Desired-Link-Based Selection}\label{sec:s1_analysis}
For a representative receiver $u$, omit its index in the selected channel powers, SIR, OP, and Gaussian components. Writing $h_{a,b,j,\ell}^{(v)}=h_{a,b,j,\ell}^{(v,u)}$, the channel coefficient becomes
\begingroup%
\setlength{\abovedisplayskip}{2.5pt}%
\setlength{\belowdisplayskip}{2.5pt}%
\setlength{\abovedisplayshortskip}{2.5pt}%
\setlength{\belowdisplayshortskip}{2.5pt}%
\setlength{\jot}{1pt}%
\begingroup%
\setlength{\abovedisplayskip}{2.5pt}%
\setlength{\abovedisplayshortskip}{2.5pt}%
\setlength{\belowdisplayskip}{1pt}%
\setlength{\belowdisplayshortskip}{1pt}%
\begingroup%
\setlength{\abovedisplayskip}{2pt}%
\setlength{\abovedisplayshortskip}{2pt}%
\setlength{\belowdisplayskip}{2pt}%
\setlength{\belowdisplayshortskip}{2pt}%
\begin{equation}
\begin{aligned}
h_{a,b,j,\ell}^{(v)}={}&\sqrt{\rho_{\mathrm t}\rho_{\mathrm r}}\,G_{a,b}^{(v)}
+\sqrt{\rho_{\mathrm t}(1-\rho_{\mathrm r})}\,R_{a,b,j}^{(v)}\\
&{}+\sqrt{\rho_{\mathrm r}(1-\rho_{\mathrm t})}\,T_{a,b,\ell}^{(v)}
\\&{}+\sqrt{(1-\rho_{\mathrm t})(1-\rho_{\mathrm r})}\,W_{a,b,j,\ell}^{(v)}.
\end{aligned}
\label{eq:fixed_receiver_channel}
\end{equation}
\endgroup
\endgroup
\endgroup

{RRH $v$'s transmit-port choice and receiver $u$'s receive-port choice depend on their respective desired-link CSI and are independent of the interference link. For $I_v$ in}~\eqref{eq:s1_gamma_interference}{, conditioning on the selected ports $(a,j)$ and $(b_v,\ell_v)$ gives}
\begin{equation}
\mbox{$\displaystyle
\begin{aligned}
&\Pr\!\left(I_v>x\mid(a,j),(b_v,\ell_v)\right)\\
&\quad=\Pr\!\left(|h^{(v)}_{a,b_v,j,\ell_v}|^2>x\right)=e^{-x},\quad x\ge0.
\end{aligned}$}
\end{equation}
{Independence across interference links then gives}
\begin{equation}
\mbox{$\displaystyle
\begin{aligned}
&\Pr\!\left(I_v>x_v,\ \forall v\ne u
\mid(a,j),\{(b_v,\ell_v)\}_{v\ne u}\right)\\
&\qquad=\prod_{v\ne u}e^{-x_v},\qquad x_v\ge0.
\end{aligned}$}
\end{equation}
{Averaging this port-independent joint distribution over the selected ports yields $Y_{\mathrm I}=I_\Sigma\sim\operatorname{Gamma}(M-1,1)$, with probability density function (PDF)}
\begingroup%
\setlength{\abovedisplayskip}{2.5pt}%
\setlength{\belowdisplayskip}{2.5pt}%
\setlength{\abovedisplayshortskip}{2.5pt}%
\setlength{\belowdisplayshortskip}{2.5pt}%
\setlength{\jot}{1pt}%
\begingroup%
\setlength{\abovedisplayskip}{2pt}%
\setlength{\abovedisplayshortskip}{2pt}%
\setlength{\belowdisplayskip}{2pt}%
\setlength{\belowdisplayshortskip}{2pt}%
\begingroup%
\setlength{\abovedisplayskip}{2pt}%
\setlength{\abovedisplayshortskip}{2pt}%
\setlength{\belowdisplayskip}{2pt}%
\setlength{\belowdisplayshortskip}{2pt}%
\begin{equation}
\mbox{$\displaystyle
f_{Y_{\mathrm I}}(y)=\frac{y^{M-2}e^{-y}}{\Gamma(M-1)},\quad y\ge0.
$}
\label{eq:s1_interference_pdf}
\end{equation}
\endgroup
\endgroup
\endgroup
\par
\begin{figure*}[!t]
\begingroup
\setlength{\abovedisplayskip}{1pt}
\setlength{\belowdisplayskip}{1pt}
\setlength{\abovedisplayshortskip}{1pt}
\setlength{\belowdisplayshortskip}{1pt}
\setcounter{eqAqSaved}{\value{equation}}
\setcounter{equation}{\getrefnumber{eq:s1_qp_def}}
\begin{equation}
A_{\mathrm d}(s;g)
=\int_{\mathbb C^q}\frac{e^{-\|\boldsymbol\theta\|^2}}{\pi^q}
\Bigg[\int_{\mathbb C}\frac{e^{-|\psi|^2}}{\pi}\prod\nolimits_{j=1}^{q}\,\left[1-Q_1\!\left(\frac{\sqrt2|\sqrt{\rho_{\mathrm t}\rho_{\mathrm r}}g+c_\Theta\theta_j+c_\Psi\psi|}{\sigma},\frac{\sqrt{2s}}{\sigma}\right)\right]\dd^2\psi\Bigg]^p\dd^{2q}\boldsymbol\theta.
\label{eq:s1_Aq}
\end{equation}
\par\vskip0.5pt\hrule height0.3pt\vskip1pt
\setcounter{equation}{\getrefnumber{eq:s1_qp_ab}}
\begin{equation}
\displaystyle
\begin{aligned}
F_{S_{\max},\mathrm d}(s)
&=\prod\nolimits_{a=1}^{B_{\mathrm r}}\prod\nolimits_{b=1}^{B_{\mathrm t}}
\Biggl\{\int_0^\infty 2\tau e^{-\tau^2}
\int_{\mathbb C^{q_{a,b}}}\frac{e^{-\|\boldsymbol\theta\|^2}}{\pi^{q_{a,b}}}
\Biggl[\int_{\mathbb C}\frac{e^{-|\psi|^2}}{\pi}\\
&\quad\times\prod\nolimits_{j=1}^{q_{a,b}}\left[1-Q_1\!\left(
\frac{\sqrt2|\sqrt{\rho_{\mathrm t}\rho_{\mathrm r}}\tau+c_{\Theta,a,b}\theta_j+c_{\Psi,a,b}\psi|}{\sigma},
\frac{\sqrt{2s}}{\sigma}\right)\right]\dd^2\psi\Biggr]^{p_{a,b}}
\dd^{2q_{a,b}}\boldsymbol\theta\,\dd\tau\Biggr\}.
\end{aligned}
\label{eq:s1_global_cdf}
\end{equation}
\par\vskip0.5pt\hrule height0.3pt\vskip1pt
\setcounter{equation}{\value{eqAqSaved}}
\endgroup
\end{figure*}
Under desired-link-based selection, $S_{\max}$ and $Y_{\mathrm I}$ are independent. Conditioned on $Y_{\mathrm I}=y$, the OP is $F_{S_{\max},\mathrm d}(\gamma y)$. Averaging over $Y_{\mathrm I}$ gives
\begingroup%
\setlength{\abovedisplayskip}{2pt}%
\setlength{\abovedisplayshortskip}{2pt}%
\setlength{\belowdisplayskip}{2pt}%
\setlength{\belowdisplayshortskip}{2pt}%
\begin{equation}
P_{\mathrm d}(\gamma)
=\frac{1}{\Gamma(M-1)}\int_0^\infty y^{M-2}e^{-y}
F_{S_{\max},\mathrm d}(\gamma y)\dd y,
\label{eq:s1_outage_outer}
\end{equation}
\endgroup
{where $F_{S_{\max},\mathrm d}$ denotes the cumulative distribution function (CDF) of $S_{\max}$.}

Receivers with identical channel statistics and average received powers have the same OP:
\begingroup%
\setlength{\abovedisplayskip}{4.5pt}%
\setlength{\abovedisplayshortskip}{4.5pt}%
\setlength{\belowdisplayskip}{1pt}%
\setlength{\belowdisplayshortskip}{1pt}%
\begingroup%
\setlength{\abovedisplayskip}{4.65pt}%
\setlength{\abovedisplayshortskip}{4.65pt}%
\setlength{\belowdisplayskip}{4.65pt}%
\setlength{\belowdisplayshortskip}{4.65pt}%
\begin{equation}
P_{\mathrm d}^{(u)}(\gamma)=P_{\mathrm d}(\gamma),
\qquad u=0,\ldots,M-1.
\label{eq:s1_all_user_op}
\end{equation}
\endgroup
\endgroup

\subsubsection{{Original Channel Model}}
\label{sec:s1_original}
\mbox{}\par\nobreak

\paragraph{Conditional CDF for a transmit--receive port pair}
To evaluate $F_{S_{\max},\mathrm d}(\gamma y)$, consider a desired-link block pair with $J$ receive and $L$ transmit ports, starting with the conditional channel-power CDF for one transmit--receive port pair.

We omit block indices in $h_{j,\ell}^{(u)}$. For the Gaussian components, both block and link indices are omitted. The coefficients $c_{\mathrm r}$, $c_{\mathrm t}$ and independent-component variance $\sigma^2$ are defined as
\begingroup
\begingroup%
\setlength{\abovedisplayskip}{2.5pt}%
\setlength{\belowdisplayskip}{2.5pt}%
\setlength{\abovedisplayshortskip}{2.5pt}%
\setlength{\belowdisplayshortskip}{2.5pt}%
\setlength{\jot}{1pt}%
\begingroup%
\setlength{\abovedisplayskip}{2.5pt}%
\setlength{\abovedisplayshortskip}{2.5pt}%
\setlength{\belowdisplayskip}{1pt}%
\setlength{\belowdisplayshortskip}{1pt}%
\begingroup%
\setlength{\abovedisplayskip}{2pt}%
\setlength{\abovedisplayshortskip}{2pt}%
\setlength{\belowdisplayskip}{2pt}%
\setlength{\belowdisplayshortskip}{2pt}%
\begin{equation}
\begin{aligned}
&c_{\mathrm r}=\sqrt{\rho_{\mathrm t}(1-\rho_{\mathrm r})},\quad c_{\mathrm t}=\sqrt{\rho_{\mathrm r}(1-\rho_{\mathrm t})},\\&
\sigma^2=(1-\rho_{\mathrm t})(1-\rho_{\mathrm r}).
\end{aligned}
\label{eq:s1_conditional_mean}
\end{equation}
\endgroup
\endgroup
\endgroup
\endgroup

Given $G=g$, $R_j=r$, and $T_\ell=t$, $h_{j,\ell}^{(u)}$ is complex Gaussian with mean $\sqrt{\rho_{\mathrm t}\rho_{\mathrm r}}g+c_{\mathrm r}r+c_{\mathrm t}t$ and variance $\sigma^2$. For $s\ge0$, the conditional channel-power CDF for this port pair is~\cite{Simon2005}
\begingroup%
\setlength{\abovedisplayskip}{2pt}%
\setlength{\abovedisplayshortskip}{2pt}%
\setlength{\belowdisplayskip}{2pt}%
\setlength{\belowdisplayshortskip}{2pt}%
\begin{equation}
\begin{aligned}
&\Pr\!\left\{|h_{j,\ell}^{(u)}|^2\le s\mid G=g,R_j=r,T_\ell=t\right\}\\&=1-Q_1\!\Bigl(\frac{\sqrt{2}|\sqrt{\rho_{\mathrm t}\rho_{\mathrm r}}\,g+c_{\mathrm r}r+c_{\mathrm t}t|}{\sigma},\frac{\sqrt{2s}}{\sigma}\Bigr)\mbox{$,$}
\end{aligned}
\label{eq:s1_single_kernel}
\end{equation}
\endgroup
where $Q_1(\cdot,\cdot)$ denotes the first-order Marcum $Q$-function.

\setstretch{1}
\setlength{\parskip}{0pt}
\setlength{\abovedisplayskip}{1pt}
\setlength{\belowdisplayskip}{1pt}
\setlength{\abovedisplayshortskip}{1pt}
\setlength{\belowdisplayshortskip}{1pt}
\begingroup

\begin{figure*}[!t]
\begingroup
\setcounter{eqResultsSaved}{\value{equation}}
\setcounter{equation}{\getrefnumber{eq:s1_global_cdf}}
\begin{equation}
\mbox{$\displaystyle\begin{aligned} P_{\mathrm d}(\gamma)&\approx\sum\nolimits_{h=1}^{N_{\mathrm I}}\xi_h\prod\nolimits_{a=1}^{B_{\mathrm r}}\prod\nolimits_{b=1}^{B_{\mathrm t}}\Biggl\{\frac1{N_{q_{a,b}}}\sum\nolimits_{{n}=1}^{N_{q_{a,b}}}\Biggl[\sum\nolimits_{i_1=1}^{N_{\mathrm{GH}}^{{(q_{a,b})}}}\sum\nolimits_{i_2=1}^{N_{\mathrm{GH}}^{{(q_{a,b})}}}\frac{w_{i_1}^{\GH,{(q_{a,b})}}w_{i_2}^{\GH,{(q_{a,b})}}}\pi\\
&\quad\times\prod\nolimits_{j=1}^{q_{a,b}}\Biggl[1-{\Qapprox}\!\Biggl(\frac{\sqrt2|\sqrt{\rho_{\mathrm t}\rho_{\mathrm r}}\tau_{{a,b,n}}+c_{\Theta,a,b}\theta_{{a,b,n},j}+c_{\Psi,a,b}(x_{i_1}^{\GH,{(q_{a,b})}}+\jj x_{i_2}^{\GH,{(q_{a,b})}})|}\sigma,\frac{\sqrt{2\gamma y_h}}\sigma\Biggr)\Biggr]\Biggr]^{p_{a,b}}\Biggr\}.\end{aligned}$}
\label{eq:s1_finite_sum_full}
\end{equation}
\par\vskip0.5pt\hrule height0.3pt\vskip1pt
\setcounter{equation}{\value{eqResultsSaved}}
\endgroup
\end{figure*}

\setstretch{1}
\paragraph{Conditional CDF of the block-pair maximum}
Using the conditional port-pair CDF in~\eqref{eq:s1_single_kernel}, we derive the CDF of the maximum channel power gain within a block pair.

Let $\boldsymbol R=(R_1,\ldots,R_J)$ and $\boldsymbol r=(r_1,\ldots,r_J)$ be the receive-
\setstretch{1}%
\setlength{\parskip}{0pt}%
port components and their realizations.
For $J\le L$, extend the port-pair analysis to all $J$ receive ports at transmit port $\ell$. Given $G=g$, $\boldsymbol R=\boldsymbol r$, and $T_\ell=t$, independence of $W_{j,\ell}$ across $j$ makes the channel power gains independent. Their maximum therefore has the conditional CDF
\begingroup%
\setlength{\abovedisplayskip}{2pt}%
\setlength{\belowdisplayskip}{2pt}%
\setlength{\abovedisplayshortskip}{2pt}%
\setlength{\belowdisplayshortskip}{2pt}%
\begin{equation}
\begin{aligned}
&\Pr\!\left\{\max_{1\le j\le J}|h_{j,\ell}^{(u)}|^2\le s\,\middle|\,G=g,\boldsymbol R=\boldsymbol r,T_\ell=t\right\}\\&=\prod\nolimits_{j=1}^{J}\Pr\!\left\{|h_{j,\ell}^{(u)}|^2\le s\,\middle|\,G=g,R_j=r_j,T_\ell=t\right\}.
\end{aligned}
\label{eq:s1_receive_product}
\end{equation}
\endgroup
\setlength{\parskip}{0.3pt}%

Averaging~\eqref{eq:s1_receive_product} over $T_\ell$ gives the conditional CDF of the maximum channel power gain over these $J$ receive ports:
\begingroup
\thinmuskip=2mu
\medmuskip=2mu
\thickmuskip=3mu
\begingroup%
\setlength{\abovedisplayskip}{2pt}%
\setlength{\belowdisplayskip}{2pt}%
\setlength{\abovedisplayshortskip}{2pt}%
\setlength{\belowdisplayshortskip}{2pt}%
\begin{equation}
	\begin{aligned}
		&\Pr\!\left\{\max_j|h_{j,\ell}^{(u)}|^2\le s
		\,\middle|\,G=g,\boldsymbol R=\boldsymbol r\right\}\\
		&=\int_{\mathbb C}\frac{e^{-|t|^2}}{\pi}
		\prod_{j=1}^{J}
		\Pr\!\left\{|h_{j,\ell}^{(u)}|^2\le s
		\mid G=g,R_j=r_j,T_\ell=t\right\}\dd^2t.
	\end{aligned}
	\label{eq:s1_transmit_component_average}
\end{equation}
\endgroup
\endgroup

where $t\in\mathbb C$ is a realization of $T_\ell$, and $\dd^2t$ denotes integration over $\mathbb C$.

We extend~\eqref{eq:s1_transmit_component_average} to all $L$ transmit ports. Given $G$ and $\boldsymbol R$, their maximum channel power gains over receive ports are independent. Their CDFs are identical since~\eqref{eq:s1_transmit_component_average} does not depend on $\ell$. Taking the $L$-th power gives the conditional CDF of the block-pair maximum:
\begingroup%
\setlength{\abovedisplayskip}{2pt}%
\setlength{\belowdisplayskip}{2pt}%
\setlength{\abovedisplayshortskip}{2pt}%
\setlength{\belowdisplayshortskip}{2pt}%
\begin{equation}
\begin{aligned}
&\Pr\!\left\{\max_{j,\ell}|h_{j,\ell}^{(u)}|^2\le s\,\middle|\,G=g,\boldsymbol R=\boldsymbol r\right\}\\&=\left[\Pr\!\left\{\max_j|h_{j,\ell}^{(u)}|^2\le s\,\middle|\,G=g,\boldsymbol R=\boldsymbol r\right\}\right]^L.
\end{aligned}
\label{eq:s1_transmit_product}
\end{equation}
\endgroup



Averaging~\eqref{eq:s1_transmit_product} over $\boldsymbol R$ gives the block-pair maximum CDF given $G=g$, with $\dd^{2J}\boldsymbol r$ integrating over $\mathbb C^J$:
\begingroup
\thinmuskip=2mu
\medmuskip=2mu
\thickmuskip=3mu
\begingroup%
\setlength{\abovedisplayskip}{2pt}%
\setlength{\belowdisplayskip}{2pt}%
\setlength{\abovedisplayshortskip}{2pt}%
\setlength{\belowdisplayshortskip}{2pt}%
\begin{equation}
\begin{aligned}
&\Pr\!\left\{\max_{j,\ell}|h_{j,\ell}^{(u)}|^2\le s\mid G=g\right\}\\
&=\int_{\mathbb C^J}\frac{e^{-\|\boldsymbol r\|^2}}{\pi^J}
\left[\Pr\!\left\{\max_j|h_{j,\ell}^{(u)}|^2\le s\mid G=g,\boldsymbol R=\boldsymbol r\right\}\right]^L\dd^{2J}\boldsymbol r.
\end{aligned}
\label{eq:s1_average_receive_components}
\end{equation}
\endgroup
\endgroup

For $L<J$, interchanging the transmit and receive ports exchanges $J$ and $L$ in~\eqref{eq:s1_average_receive_components}, leaving a joint integral over the $L$ transmit-port components. Retaining the smaller set thus reduces the complex integration dimension to $\min(J,L)$.

Let $\Psi$ denote a component averaged out from the larger of $\{R_j\}$ and $\{T_\ell\}$, and let $\boldsymbol\Theta=(\Theta_1,\ldots,\Theta_q)$ collect the retained smaller set. Their coefficients $c_\Psi,c_\Theta$ and the set sizes $p,q$ are defined by
\begingroup
\setlength{\abovedisplayskip}{1.4pt}
\setlength{\belowdisplayskip}{1.4pt}
\setlength{\abovedisplayshortskip}{1.4pt}
\setlength{\belowdisplayshortskip}{1.4pt}
\begin{equation}
\displaystyle
\begin{aligned}
q&=\min(J,L),\qquad p=\max(J,L),\\
(c_\Theta,c_\Psi)&=\begin{cases}(c_{\mathrm r},c_{\mathrm t}),&J\le L,\\(c_{\mathrm t},c_{\mathrm r}),&L<J.\end{cases}
\end{aligned}
\label{eq:s1_qp_def}
\end{equation}
\endgroup

The variables $\Theta_1,\ldots,\Theta_q,\Psi,G$ are independent $\CN(0,1)$ variables. The block-pair maximum CDF given $G=g$ is denoted by $A_{\mathrm d}(s;g)$ and given in~\eqref{eq:s1_Aq}.
\addtocounter{equation}{1}
Here, $\boldsymbol\theta$ is a realization of $\boldsymbol\Theta$, and $\dd^{2q}\boldsymbol\theta$ denotes integration over $\mathbb C^q$.

\paragraph{CDF of the overall maximum channel power}
Averaging $A_{\mathrm d}(s;G)$ over $G$ gives the unconditional CDF of the block-pair maximum:
\begingroup%
\setlength{\abovedisplayskip}{1.4pt}%
\setlength{\belowdisplayskip}{1.4pt}%
\setlength{\abovedisplayshortskip}{1.4pt}%
\setlength{\belowdisplayshortskip}{1.4pt}%
\begin{equation}
\displaystyle
\Pr\!\left\{\max_{j,\ell}|h_{j,\ell}^{(u)}|^2\le s\right\}
=\E_G\!\left[A_{\mathrm d}(s;G)\right]\mbox{$.$}
\label{eq:dimred_unified_qp}
\end{equation}
\endgroup

Write $G=\tau e^{\mathrm{i}\phi}$, where $\tau=|G|$. Rotation by $-\phi$ preserves the channel powers and, by circular symmetry, the joint distribution of $\boldsymbol\Theta$ and $\Psi$. Thus, $A_{\mathrm d}$ depends on $G$ only through $|G|$, whose PDF for $G\sim\CN(0,1)$ is
\begingroup%
\setlength{\abovedisplayskip}{1.4pt}%
\setlength{\belowdisplayskip}{1.4pt}%
\setlength{\abovedisplayshortskip}{1.4pt}%
\setlength{\belowdisplayshortskip}{1.4pt}%
\begin{equation}
\displaystyle
f_{|G|}(\tau)=2\tau e^{-\tau^2},\qquad \tau\ge0.
\label{eq:s1_G_magnitude_pdf}
\end{equation}
\endgroup
Using~\eqref{eq:s1_G_magnitude_pdf}, the expectation in~\eqref{eq:dimred_unified_qp} gives the unconditional block-pair maximum CDF as
\begingroup%
\setlength{\abovedisplayskip}{1.4pt}%
\setlength{\belowdisplayskip}{1.4pt}%
\setlength{\abovedisplayshortskip}{1.4pt}%
\setlength{\belowdisplayshortskip}{1.4pt}%
\begin{equation}
\displaystyle
\Pr\!\left\{\max_{j,\ell}|h_{j,\ell}^{(u)}|^2\le s\right\}
=\int_0^\infty 2\tau e^{-\tau^2}A_{\mathrm d}(s;\tau)\,\dd\tau.
\label{eq:s1_block_continuous_full}
\end{equation}
\endgroup

{To extend the analysis to all block pairs, we restore the block indices.} For block pair $(a,b)$, let
\begingroup%
\setlength{\abovedisplayskip}{1.4pt}%
\setlength{\belowdisplayskip}{1.4pt}%
\setlength{\abovedisplayshortskip}{1.4pt}%
\setlength{\belowdisplayshortskip}{1.4pt}%
\begin{equation}
q_{a,b}=\min(J_a,L_b),\qquad
p_{a,b}=\max(J_a,L_b).
\label{eq:s1_qp_ab}
\end{equation}
\endgroup

\leavevmode\label{layoutstart:30}The coefficients $c_{\Theta,a,b}$ and $c_{\Psi,a,b}$ follow~\eqref{eq:s1_qp_def} with $J=J_a$ and $L=L_b$. Substituting~\eqref{eq:s1_Aq} into~\eqref{eq:s1_block_continuous_full} and multiplying across independent block pairs gives the overall maximum desired-channel power CDF in~\eqref{eq:s1_global_cdf}.\label{layoutintro:30}

\addtocounter{equation}{1}

\begin{figure*}[!t]
\begingroup
\setlength{\abovedisplayskip}{1.4pt}
\setlength{\belowdisplayskip}{1.4pt}
\setlength{\abovedisplayshortskip}{1.4pt}
\setlength{\belowdisplayshortskip}{1.4pt}
\setcounter{eqEprResultsSaved}{\value{equation}}
\setcounter{equation}{\getrefnumber{eq:s1epr_continuous_outage}}
\setcounter{equation}{\getrefnumber{eq:s1epr_single_cdf}}
\begingroup%
\setlength{\abovedisplayskip}{1.1pt}%
\setlength{\belowdisplayskip}{1.1pt}%
\setlength{\abovedisplayshortskip}{1.1pt}%
\setlength{\belowdisplayshortskip}{1.1pt}%
\thinmuskip=2.1mu\medmuskip=3.1mu\thickmuskip=4.1mu%
\begin{equation}
\begin{aligned}
&\Pr\!\left\{\max_\ell|\widetilde h_{j,\ell}^{(u)}|^2\le s\mid G=g\right\}=\int_{\mathbb C}\frac{e^{-|r|^2}}\pi
\left[\Pr\!\left\{|\widetilde h_{j,\ell}^{(u)}|^2\le s\mid G=g,R_j=r\right\}\right]^L\dd^2r.
\end{aligned}
\label{eq:s1epr_receive_cdf}
\end{equation}
\endgroup\par\vskip0.5pt\hrule height0.3pt\vskip1pt
\begingroup%
\setlength{\abovedisplayskip}{1.1pt}%
\setlength{\belowdisplayskip}{1.1pt}%
\setlength{\abovedisplayshortskip}{1.1pt}%
\setlength{\belowdisplayshortskip}{1.1pt}%
\thinmuskip=2.1mu\medmuskip=3.1mu\thickmuskip=4.1mu%
\begin{equation}
\begin{aligned}
&\Pr\!\left\{\max_{j,\ell}|\widetilde h_{j,\ell}^{(u)}|^2\le s\mid G=g\right\}=\left[\Pr\!\left\{\max_\ell|\widetilde h_{j,\ell}^{(u)}|^2\le s\mid G=g\right\}\right]^J.
\end{aligned}
\label{eq:s1epr_conditional_block}
\end{equation}
\endgroup\par\vskip0.5pt\hrule height0.3pt\vskip1pt
\setcounter{equation}{\value{eqEprResultsSaved}}
\endgroup
\end{figure*}
\paragraph{Numerical evaluation of the OP}
\leavevmode\label{layoutstart:31}{We evaluate the OP in}~\eqref{eq:s1_outage_outer} {using the CDF in}~\eqref{eq:s1_global_cdf}{. For the interference power $Y_{\mathrm I}\sim\operatorname{Gamma}(M-1,1)$, generalized Gauss--Laguerre quadrature with parameter $M-2$ gives nodes and weights $(y_h,w_h)_{h=1}^{N_{\mathrm I}}$. Set $\xi_h=w_h/\Gamma(M-1)$.}

\par\begingroup\emergencystretch=1em
\indent\leavevmode\label{layoutstart:32}\label{layoutintro:32}{For $q=q_{a,b}$, transformed scrambled Sobol points $(\tau_{a,b,n},\boldsymbol\theta_{a,b,n})_{n=1}^{N_q}$ approximate the shared-component average with equal weights}~\cite{Joe2008Sobol}{. Gauss--Hermite quadrature with nodes and weights $(x_i^{\GH,(q)},w_i^{\GH,(q)})_{i=1}^{N_{\mathrm{GH}}^{(q)}}$ integrates each real component of $\Psi$ with weight $e^{-x^2}$}~\cite{Golub1969}{.}\par\begingroup\interlinepenalty=10000{Applying these rules and the Lugannani–Rice (LR)  approximation $\widetilde Q_1$ from Appendix}~\ref{app:elr2} {gives the finite-sum OP in}~\eqref{eq:s1_finite_sum_full}{.}\par\endgroup
\par\endgroup
\addtocounter{equation}{1}
\endgroup

\setstretch{1}
\setlength{\parskip}{0.3pt}
\thinmuskip=2mu
\medmuskip=3mu
\thickmuskip=4mu
\subsubsection{EPR Approximation}\label{sec:s1_epr}
\label{sec:common_epr}
\mbox{}\par

\paragraph{EPR channel model} To reduce the integration dimension, we approximate the receive-port correlation. For two distinct receive ports in one block, the channel vectors over a common transmit block of $L$ ports have cross-covariance matrix, from~\eqref{eq:common_correlations},
\begingroup
\setlength{\abovedisplayskip}{0pt}
\setlength{\belowdisplayskip}{0pt}
\setlength{\belowdisplayshortskip}{0pt}
\begingroup%
\setlength{\abovedisplayskip}{1.5pt}%
\setlength{\belowdisplayskip}{1.5pt}%
\setlength{\abovedisplayshortskip}{1.5pt}%
\setlength{\belowdisplayshortskip}{1.5pt}%
\begin{equation}
\bm C_L={\rho_{\mathrm r}\rho_{\mathrm t}}\bm1_L\bm1_L^{\mathsf H}+{\rho_{\mathrm r}(1-\rho_{\mathrm t})}\bm I_L.
\label{eq:common_cross_cov}
\end{equation}
\endgroup
\endgroup

Here, $\bm1_L$ is the length-$L$ all-ones vector, $\bm I_L$ the $L\times L$ identity, and $(\cdot)^{\mathsf H}$ the Hermitian transpose. Replacing the diagonal term in~\eqref{eq:common_cross_cov} by a rank-one matrix of equal Frobenius norm yields the cross-covariance $\alpha_L\bm1_L\bm1_L^{\mathsf H}$, where
\begingroup
\setlength{\abovedisplayskip}{0pt}
\setlength{\belowdisplayskip}{0pt}
\setlength{\abovedisplayshortskip}{0pt}
\setlength{\belowdisplayshortskip}{0pt}
\begingroup%
\setlength{\abovedisplayskip}{1.5pt}%
\setlength{\belowdisplayskip}{1.5pt}%
\setlength{\abovedisplayshortskip}{1.5pt}%
\setlength{\belowdisplayshortskip}{1.5pt}%
\begin{equation}
\mbox{$\displaystyle
\alpha_L=\rho_{\mathrm r}\rho_{\mathrm t}+\frac{\rho_{\mathrm r}(1-\rho_{\mathrm t})}{\sqrt L}.
$}
\label{eq:common_epr_alpha}
\end{equation}
\endgroup
\endgroup

For each transmit block $b$, set $L=L_b$. {We approximate} $h_{a,b,j,\ell}^{(v)}$ {by the EPR channel}
\begingroup
\setlength{\abovedisplayskip}{1pt}
\setlength{\belowdisplayskip}{1pt}
\setlength{\abovedisplayshortskip}{1pt}
\setlength{\belowdisplayshortskip}{1pt}
\begingroup%
\setlength{\abovedisplayskip}{1.5pt}%
\setlength{\belowdisplayskip}{1.5pt}%
\setlength{\abovedisplayshortskip}{1.5pt}%
\setlength{\belowdisplayshortskip}{1.5pt}%
\begin{equation}
\begin{aligned}
\widetilde h_{a,b,j,\ell}^{(v)}
={}&\sqrt{\alpha_{L_b}}\,G_{a,b}^{(v)}
+\sqrt{\rho_{\mathrm t}-\alpha_{L_b}}\,R_{a,b,j}^{(v)}\\[-2pt]
&{}+\sqrt{1-\rho_{\mathrm t}}\,W_{a,b,j,\ell}^{(v)},
\end{aligned}
\label{eq:common_epr_channel}
\end{equation}
\endgroup
\endgroup

where the Gaussian components are independent $\CN(0,1)$ variables. Within block pair $(a,b)$, $G_{a,b}^{(v)}$ is common to all port pairs, $R_{a,b,j}^{(v)}$ to all transmit ports at receive port $j$, and $W_{a,b,j,\ell}^{(v)}$ is specific to $(j,\ell)$.

\begin{proposition}\label{prop:epr_consistency}
{For fixed finite block sizes $J=J_a$ and $L=L_b$, the EPR channel in~\eqref{eq:common_epr_channel} preserves the unit average channel power and the transmit-port correlation at each receive port:
\begingroup
\setlength{\abovedisplayskip}{0pt}
\setlength{\belowdisplayskip}{0pt}
\setlength{\abovedisplayshortskip}{0pt}
\setlength{\belowdisplayshortskip}{0pt}
\begingroup%
\setlength{\abovedisplayskip}{1.5pt}%
\setlength{\belowdisplayskip}{1.5pt}%
\setlength{\abovedisplayshortskip}{1.5pt}%
\setlength{\belowdisplayshortskip}{1.5pt}%
\begin{equation}
\E|\widetilde h_{a,b,j,\ell}^{(v)}|^2=1,\qquad
\E[\widetilde h_{a,b,j,\ell}^{(v)}\widetilde h_{a,b,j,m}^{(v)*}]={\rho_{\mathrm t}},\quad \ell\ne m.
\label{eq:epr_preserved_statistics}
\end{equation}
\endgroup
\endgroup
With $\widetilde{\bm C}_L=\alpha_L\bm1_L\bm1_L^{\mathsf H}$, the {normalized cross-covariance approximation error}, {measured using the Frobenius norm} $\|\cdot\|_F$, is
\begingroup
\setlength{\abovedisplayskip}{0pt}
\setlength{\belowdisplayskip}{0pt}
\setlength{\abovedisplayshortskip}{0pt}
\setlength{\belowdisplayshortskip}{0pt}
\begingroup%
\setlength{\abovedisplayskip}{1.5pt}%
\setlength{\belowdisplayskip}{1.5pt}%
\setlength{\abovedisplayshortskip}{1.5pt}%
\setlength{\belowdisplayshortskip}{1.5pt}%
\begin{equation}
\mbox{$\displaystyle
\frac{\|\bm C_L-\widetilde{\bm C}_L\|_F}{\|\bm C_L\|_F}
=\frac{(1-\rho_{\mathrm t})\sqrt{2(L-\sqrt L)}}
{\sqrt{L+L(L-1)\rho_{\mathrm t}^{2}}}.
$}
\label{eq:common_epr_cov_error}
\end{equation}
\endgroup
\endgroup
{For fixed $0<\rho_{\mathrm t}<1$, this error increases from zero at $L=1$, then decreases to zero at rate $O(L^{-1/2})$. For fixed $J,L$, as $(\rho_{\mathrm t},\rho_{\mathrm r})\to(1,1)$, both channel models converge in mean square to the same Gaussian component. Their block-pair maximum channel-power CDFs therefore converge to $1-e^{-s}$}}

\end{proposition}
\begin{IEEEproof}
See Appendix~\ref{app:epr_consistency}.
\end{IEEEproof}

\par
\begin{figure*}[!t]
\begingroup
\thinmuskip=2mu\medmuskip=3mu\thickmuskip=4mu
\setcounter{eqEprResultsSaved}{\value{equation}}
\setcounter{equation}{\getrefnumber{eq:s1epr_continuous_outage}}
\begin{equation}
\revisionformula{\begin{aligned}
P_{\mathrm d}^{\mathrm{EPR}}(\gamma)
&\mbox{$=$}\frac1{\Gamma(M-1)}\int_0^\infty y^{M-2}e^{-y}
\prod\nolimits_{a=1}^{B_{\mathrm r}}\prod\nolimits_{b=1}^{B_{\mathrm t}}
\Bigg\{\int_0^\infty 2\tau e^{-\tau^2}
\Bigg[\int_{\mathbb C}\frac{e^{-|r|^2}}\pi\\
&\quad\times\Biggl[1-\widetilde Q_1\!\Biggl(
\sqrt{\frac2{1-\rho_{\mathrm t}}}
\left|\sqrt{\alpha_{L_b}}\tau+\sqrt{\rho_{\mathrm t}-\alpha_{L_b}}r\right|,
\sqrt{\frac{2\gamma y}{1-\rho_{\mathrm t}}}\Biggr)\Biggr]^{L_b}
\dd^2r\Bigg]^{J_a}\dd\tau\Bigg\}\dd y.
\end{aligned}}
\label{eq:s1epr_continuous_full}
\end{equation}
\par\vskip0.5pt\hrule height0.3pt\vskip1pt
\begin{equation}
\revisionformula{\mbox{$\displaystyle\begin{aligned}
P_{\mathrm d}^{\mathrm{EPR}}(\gamma) &\approx{}\sum\nolimits_{h=1}^{{N_{\mathrm I}}}\xi_h \prod\nolimits_{a=1}^{B_{\mathrm r}}\prod\nolimits_{b=1}^{B_{\mathrm t}} \Bigg\{ \sum\nolimits_{i=1}^{{N_{\mathrm{GL}}}}w_i^{\GL} \Bigg[ \sum\nolimits_{i_1=1}^{{N_{\mathrm{GH}}}}\sum\nolimits_{i_2=1}^{{N_{\mathrm{GH}}}} \frac{w_{i_1}^{\GH}w_{i_2}^{\GH}}{\pi}\\
&\quad \Biggl[1-{\Qapprox}\!\Biggl( {\sqrt{\frac{2}{1-\rho_{\mathrm t}}}\left|\sqrt{\alpha_{L_b}}\tau_i +\sqrt{\rho_{\mathrm t}-\alpha_{L_b}}(x_{i_1}^{\GH}+\jj x_{i_2}^{\GH})\right|}, {\sqrt{\frac{2\gamma y_h}{1-\rho_{\mathrm t}}}} \Biggr)\Biggr]^{L_b} \Bigg]^{J_a} \Bigg\}.
\end{aligned}$}}
\label{eq:qapprox_final_sum}
\end{equation}
\par\vskip0.5pt\hrule height0.3pt\vskip1pt
\setcounter{equation}{\value{eqEprResultsSaved}}
\endgroup
\end{figure*}
\paragraph{Conditional CDF of the block-pair maximum}
\begingroup
For an EPR desired-link block pair with $J$ receive and $L$ transmit ports, omit block indices and Gaussian-component link indices as before. We first consider a single transmit--receive port pair.

Given $G=g$ and $R_j=r$, the channel is complex Gaussian with mean $\sqrt{\alpha_L}g+\sqrt{\rho_{\mathrm t}-\alpha_L}r$ and variance $1-\rho_{\mathrm t}$. The conditional port-pair channel-power CDF is
\begingroup
\setlength{\abovedisplayskip}{1pt}
\setlength{\belowdisplayskip}{1pt}
\setlength{\abovedisplayshortskip}{1pt}
\setlength{\belowdisplayshortskip}{1pt}
\begingroup%
\setlength{\abovedisplayskip}{1.5pt}%
\setlength{\belowdisplayskip}{1.5pt}%
\setlength{\abovedisplayshortskip}{1.5pt}%
\setlength{\belowdisplayshortskip}{1.5pt}%
\predisplaypenalty=0%
\begin{equation}
\begin{aligned}
&\Pr\!\left\{|\widetilde h_{j,\ell}^{(u)}|^2\le s\mid G=g,R_j=r\right\}\quad \\[-2pt]&=1-Q_1\!\left(\frac{\sqrt2\left|\sqrt{\alpha_L}g+\sqrt{\rho_{\mathrm t}-\alpha_L}r\right|}{\sqrt{1-\rho_{\mathrm t}}},\sqrt{\frac{2s}{1-\rho_{\mathrm t}}}\right).
\end{aligned}
\label{eq:s1epr_single_cdf}
\end{equation}
\endgroup
\endgroup

\setlength{\parskip}{0.3pt}%
We extend~\eqref{eq:s1epr_single_cdf} to all $L$ transmit ports at receive port $j$. Given $G=g$ and $R_j=r$, the channel power gains are independent since $W_{j,\ell}$ are independent across $\ell$. Their CDFs are identical because~\eqref{eq:s1epr_single_cdf} does not depend on $\ell$. Its $L$-th power therefore gives the maximum channel-power CDF.

\setlength{\parskip}{0.3pt}
\begingroup
\setlength{\abovedisplayskip}{0pt}
\setlength{\belowdisplayskip}{0pt}
\setlength{\abovedisplayshortskip}{0pt}
\setlength{\belowdisplayshortskip}{0pt}
\interlinepenalty=10000
Averaging over $R_j$ gives the CDF of this maximum given $G=g$, as expressed in~\eqref{eq:s1epr_receive_cdf}.
\addtocounter{equation}{1}
\endgroup
Here, $r$ is a realization of $R_j$, and $\dd^2r$ denotes integration over $\mathbb C$.

\leavevmode\label{layoutstart:40}Given $G=g$, independence of the remaining Gaussian components across receive ports makes the maxima independent. Their CDFs coincide since~\eqref{eq:s1epr_receive_cdf} is independent of $j$. Its $J$-th power gives the conditional block-pair maximum CDF in~\eqref{eq:s1epr_conditional_block}.
\addtocounter{equation}{1}


\endgroup
\setlength{\parskip}{0.3pt}
\paragraph{CDF of the overall maximum channel power}
As in~\eqref{eq:s1_block_continuous_full}, the CDF in~\eqref{eq:s1epr_conditional_block} depends on $G$ only through $\tau=|G|$. Averaging with the PDF in~\eqref{eq:s1_G_magnitude_pdf} gives the unconditional block-pair maximum CDF:
\begingroup
\setlength{\abovedisplayskip}{1.5pt}
\setlength{\belowdisplayskip}{1.5pt}
\setlength{\abovedisplayshortskip}{1.5pt}
\setlength{\belowdisplayshortskip}{1.5pt}
\begingroup%
\setlength{\abovedisplayskip}{1.5pt}%
\setlength{\belowdisplayskip}{1.5pt}%
\setlength{\abovedisplayshortskip}{1.5pt}%
\setlength{\belowdisplayshortskip}{1.5pt}%
\begin{equation}
\begin{aligned}
&\Pr\!\left\{\max_{j,\ell}|\widetilde h_{j,\ell}^{(u)}|^2\le s\right\}\\
&=\int_0^\infty 2\tau e^{-\tau^2}
\Pr\!\left\{\max_{j,\ell}|\widetilde h_{j,\ell}^{(u)}|^2\le s\mid G=\tau\right\}\dd\tau.
\end{aligned}
\label{eq:s1epr_block_radial}
\end{equation}
\endgroup
\endgroup

Restoring receive-block index $a$ and transmit-block index $b$, set $J=J_a$ and $L=L_b$ in~\eqref{eq:s1epr_block_radial}. Multiplying across independent block pairs gives the CDF of the maximum desired-channel power gain over all ports:
\begingroup%
\setlength{\abovedisplayskip}{1.5pt}%
\setlength{\belowdisplayskip}{1.5pt}%
\setlength{\abovedisplayshortskip}{1.5pt}%
\setlength{\belowdisplayshortskip}{1.5pt}%
\begin{equation}
F_{S_{\max},\mathrm d}^{\mathrm{EPR}}(s)
=\prod\nolimits_{a=1}^{B_{\mathrm r}}\prod\nolimits_{b=1}^{B_{\mathrm t}}
\Pr\!\left\{\max_{j,\ell}|\widetilde h_{a,b,j,\ell}^{(u)}|^2\le s\right\}.
\label{eq:s1epr_global_cdf}
\end{equation}
\endgroup
\paragraph{Integral and finite-sum expressions for the OP}

%
%
%
\begingroup
\makeatletter
\edef\@currentlabel{\getrefnumber{eq:s1epr_global_cdf}}
\label{eq:s1epr_continuous_outage}
\makeatother
\endgroup

\leavevmode\label{layoutstart:44}
Substituting~\eqref{eq:s1epr_block_radial} and~\eqref{eq:s1epr_global_cdf} into~\eqref{eq:s1_outage_outer} and replacing $Q_1$ by the LR approximation $\widetilde Q_1$ gives the EPR OP integral in~\eqref{eq:s1epr_continuous_full}.
\label{layoutintro:44}

\addtocounter{equation}{1}

\leavevmode\label{layoutstart:45}For the finite-sum approximation, we reuse the nodes and weights $(y_h,\xi_h)$ for $Y_{\mathrm I}$. 
Let $(\tau_i,w_i^{\GL})_{i=1}^{N_{\mathrm{GL}}}$ be transformed Gauss--Laguerre nodes and weights for the amplitude PDF in~\eqref{eq:s1_G_magnitude_pdf}. For the real and imaginary parts of $R_j$, use common Gauss--Hermite nodes and weights $(x_i^{\GH},w_i^{\GH})_{i=1}^{N_{\mathrm{GH}}}$ for $e^{-x^2}$. Applying these rules to~\eqref{eq:s1epr_continuous_full} gives the finite-sum OP in~\eqref{eq:qapprox_final_sum}.
\label{layoutintro:45}

\addtocounter{equation}{1}

\subsection{Outage Probability With Coordinated Port Selection}\label{sec:s2_analysis}
We analyze the designated receiver's OP in~\eqref{eq:s2_event} under the original model and EPR approximation, then consider non-designated receivers. For the designated receiver $u$, we omit its index in channel coefficients, selected channel power gains, SINR, and OP, as in~\eqref{eq:fixed_receiver_channel}. {{Let $\eta_u=\sigma_{z,u}^{2}/(P_ud_{u,u}^{-\alpha})$ denote the normalized noise power.}}

\thinmuskip=2mu
\medmuskip=3mu
\thickmuskip=4mu
\par
\setlength{\parskip}{0.3pt}
\setstretch{1}
\setlength{\parskip}{0pt}
\begingroup
\setstretch{1}
\setlength{\parskip}{0.3pt}
\subsubsection{Original Channel Model}
\mbox{}\par

\paragraph{Conditional distributions of the transmit-block maximum and minimum}
\sTwoPara{Consider receive block $a$ and transmit block $b$ of RRH $v$, with $L=L_b$. {At receive port $(a,j)$, write $h_{j,\ell}^{(v)}=h_{a,b,j,\ell}^{(v)}$ and denote the shared Gaussian components by $G$, $R_j$, and $T_\ell$. We first consider one port pair.}}
\sTwoPara{Given $G=g$, $R_j=r$, and $T_\ell=t$, the coefficients in~\eqref{eq:s1_conditional_mean} give the conditional channel-power CDF and PDF as}
\begingroup
\setlength{\abovedisplayskip}{0.5pt}
\setlength{\belowdisplayskip}{0.5pt}
\setlength{\abovedisplayshortskip}{0.5pt}
\setlength{\belowdisplayshortskip}{0.5pt}
\thinmuskip=2mu
\medmuskip=2mu
\thickmuskip=3mu
\begingroup%
\setlength{\abovedisplayskip}{0.5pt}%
\setlength{\belowdisplayskip}{0.5pt}%
\setlength{\abovedisplayshortskip}{0.5pt}%
\setlength{\belowdisplayshortskip}{0.5pt}%
\begin{equation}
\begin{aligned}
&F_{|h_{j,\ell}^{(v)}|^2}(x\mid {g},r,t)
\\&=1-\widetilde Q_1\!\left(
\frac{\sqrt{2}|\sqrt{\rho_{\mathrm t}\rho_{\mathrm r}}{g}+c_{\mathrm r}r+c_{\mathrm t}t|}{\sigma},
\frac{\sqrt{2x}}{\sigma}\right),\quad x\ge0.
\end{aligned}
\label{eq:s2_original_Q}
\end{equation}
\endgroup
\begingroup%
\setlength{\abovedisplayskip}{0.5pt}%
\setlength{\belowdisplayskip}{0.5pt}%
\setlength{\abovedisplayshortskip}{0.5pt}%
\setlength{\belowdisplayshortskip}{0.5pt}%
\begin{equation}
\pendingoldmath{f_{|h_{j,\ell}^{(v)}|^2}(x\mid {g},r,t)
=\frac{\partial}{\partial x}F_{|h_{j,\ell}^{(v)}|^2}(x\mid {g},r,t),}
\label{eq:s2_original_g}
\end{equation}
\endgroup
\noindent where the LR approximation $\widetilde Q_1$ and the explicit PDF are given in Appendix~\ref{app:elr2}.
\sTwoPara{We extend~\eqref{eq:s2_original_Q} to all $L$ transmit ports at receive port $j$. Given $G=g$, $\bm T=\bm t=(t_1,\ldots,t_L)$, and $R_j=r$, the channel power gains are independent because $W_{j,\ell}$ are independent across $\ell$. Their maximum CDF and minimum survival function are products of the corresponding port-pair functions.}

\sTwoPara{Averaging these products over $R_j$ gives the maximum channel-power CDF and minimum channel-power survival function given $G=g$ and $\bm T=\bm t$:}
\begingroup%
\setlength{\abovedisplayskip}{0.5pt}%
\setlength{\belowdisplayskip}{0.5pt}%
\setlength{\abovedisplayshortskip}{0.5pt}%
\setlength{\belowdisplayshortskip}{0.5pt}%
\begin{equation}
\pendingoldmath{\begin{aligned}
F_{\max,L}(x\mid {g},\bm t)
&=\int_{\mathbb C}\frac{e^{-|r|^2}}{\pi}
\prod\nolimits_{\ell=1}^{L}F_{|h_{j,\ell}^{(v)}|^2}(x\mid {g},r,t_\ell)\dd^2r,
\end{aligned}}
\label{eq:s2_original_FS}
\end{equation}
\endgroup
\begingroup
\thinmuskip=1mu
\thickmuskip=2mu
\begingroup%
\setlength{\abovedisplayskip}{0.5pt}%
\setlength{\belowdisplayskip}{0.5pt}%
\setlength{\abovedisplayshortskip}{0.5pt}%
\setlength{\belowdisplayshortskip}{0.5pt}%
\begin{equation}
\overline F_{\min,L}(x\mid {g},\bm t)
=\int_{\mathbb C}\frac{e^{-|r|^2}}{\pi}
\prod\nolimits_{\ell=1}^{L}\bigl[1-F_{|h_{j,\ell}^{(v)}|^2}(x\mid {g},r,t_\ell)\bigr]\dd^2r.
\label{eq:s2_original_SF}
\end{equation}
\endgroup
\endgroup
\endgroup
\sTwoPara{The corresponding conditional PDFs of the maximum and	minimum channel powers are obtained by differentiation as}
\begingroup%
\setlength{\abovedisplayskip}{0.5pt}%
\setlength{\belowdisplayskip}{0.5pt}%
\setlength{\abovedisplayshortskip}{0.5pt}%
\setlength{\belowdisplayshortskip}{0.5pt}%
\begin{equation}
\begin{aligned}
&f_{\max,L}(x\mid {g},\bm t)=\int_{\mathbb C}\frac{e^{-|r|^2}}{\pi}\sum\nolimits_{m=1}^{L}\\&\times f_{|h_{j,m}^{(v)}|^2}(x\mid {g},r,t_m)\prod\nolimits_{\substack{\ell=1\\\ell\ne m}}^{L}F_{|h_{j,\ell}^{(v)}|^2}(x\mid {g},r,t_\ell)\dd^2r,
\end{aligned}
\label{eq:s2_block_a}
\end{equation}
\endgroup
\begingroup%
\setlength{\abovedisplayskip}{0.5pt}%
\setlength{\belowdisplayskip}{0.5pt}%
\setlength{\abovedisplayshortskip}{0.5pt}%
\setlength{\belowdisplayshortskip}{0.5pt}%
\begin{equation}
\begin{aligned}
&f_{\min,L}(x\mid {g},\bm t)=\int_{\mathbb C}\frac{e^{-|r|^2}}{\pi}\sum\nolimits_{m=1}^{L}\\&\times f_{|h_{j,m}^{(v)}|^2}(x\mid {g},r,t_m)\prod\nolimits_{\substack{\ell=1\\\ell\ne m}}^{L}\bigl[1-F_{|h_{j,\ell}^{(v)}|^2}(x\mid {g},r,t_\ell)\bigr]\dd^2r.
\end{aligned}
\label{eq:s2_block_b}
\end{equation}
\endgroup

\begingroup
\setlength{\parskip}{0pt}
\begin{figure*}[!t]
\begingroup
\setlength{\abovedisplayskip}{0.5pt}
\setlength{\belowdisplayskip}{0.5pt}
\setlength{\abovedisplayshortskip}{0.5pt}
\setlength{\belowdisplayshortskip}{0.5pt}
\setcounter{eqS2BlockSaved}{\value{equation}}
\setcounter{equation}{\getrefnumber{eq:s2_exact_average}}
\begin{equation}
\begin{aligned}
&P_{\mathrm c}(\gamma)=\prod\nolimits_{a=1}^{B_{\mathrm r}}
\int_{\mathbb C^{MB_{\mathrm t}}}\int_{\mathbb C^{MN_{\mathrm t}}}\left[\frac12+\frac1\pi\int_0^\infty
\frac{\operatorname{Im}H(\omega;\gamma\mid\bm g_a,\bm t_a)}{\omega}\dd\omega\right]^{J_a}\\
&\quad\times\prod\nolimits_{v=0}^{M-1}\prod\nolimits_{b=1}^{B_{\mathrm t}}
\left[\frac{e^{-|g_{a,b}^{(v)}|^2}}{\pi}
\prod\nolimits_{\ell=1}^{L_b}\frac{e^{-|t_{a,b,\ell}^{(v)}|^2}}{\pi}\right]
\dd\bm g_a\,\dd\bm t_a.
\end{aligned}
\label{eq:s2_gp_original_op}
\end{equation}
\par\vskip0.5pt\hrule height0.3pt\vskip1pt
\setcounter{equation}{\value{eqS2BlockSaved}}
\endgroup
\end{figure*}
\endgroup

\begingroup
\setlength{\parskip}{0pt}
\begin{figure*}[!t]
\begingroup
\setlength{\jot}{0pt}
\setlength{\abovedisplayskip}{0.5pt}
\setlength{\belowdisplayskip}{0.5pt}
\setlength{\abovedisplayshortskip}{0.5pt}
\setlength{\belowdisplayshortskip}{0.5pt}
\setcounter{eqS2SumSaved}{\value{equation}}
\setcounter{equation}{\getrefnumber{eq:s2_gp_conditional_sum}}
\begin{equation}
\pendingoldmath{\begin{aligned}
P_{\mathrm c}(\gamma) &\approx\prod\nolimits_{a=1}^{B_{\mathrm r}}\frac1{N_{\mathrm{out}}} \sum\nolimits_{n=1}^{N_{\mathrm{out}}} \Biggl[\frac12+\frac1\pi\sum\nolimits_{d=1}^{N^\omega} \frac{w_d^\omega}{\omega_d}\operatorname{Im}\Biggl\{ {e^{\jj\omega_d\eta_u}}\left[\sum\nolimits_{h=1}^{N^s}w^s_h e^{-\jj\omega_d s_h/\gamma} f_S^{\GH}(s_h\mid{\bm g_{a,n}^{(u)}},\bm t_{a,n}^{(u)})\right]\\
&\quad \times\prod\nolimits_{\substack{v=0\\v\ne u}}^{M-1}\left[\sum\nolimits_{i=1}^{N^{x,(v)}}w_i^{x,(v)} e^{\jj\omega_d x_i^{(v)}} f_{I_v}^{\GH}(x_i^{(v)}\mid{\bm g_{a,n}^{(v)}},\bm t_{a,n}^{(v)})\right] \Biggr\}\Biggr]^{J_a}.
\end{aligned}}
\label{eq:s2_gp_original_sum}
\end{equation}
\par\vskip0.5pt\hrule height0.3pt\vskip1pt
\setcounter{equation}{\value{eqS2SumSaved}}
\endgroup
\par\smallskip\begingroup\makeatletter\def\@captype{table}\makeatother
\centering
\caption{Original-model and EPR conditioning and block functions}
\label{tab:s2_epr_comparison}
\begingroup
\footnotesize
\setlength{\tabcolsep}{5pt}
\renewcommand{\arraystretch}{1.05}
\setlength{\aboverulesep}{0.65pt}
\setlength{\belowrulesep}{0.65pt}
\begin{tabular*}{\textwidth}{@{\extracolsep{\fill}}>{\raggedright\arraybackslash}m{0.23\textwidth}>{\raggedright\arraybackslash}m{0.36\textwidth}>{\raggedright\arraybackslash}m{0.36\textwidth}@{}}
\toprule
\multicolumn{1}{c}{Quantity} & \multicolumn{1}{c}{Original model} & \multicolumn{1}{c}{EPR approximation} \\
\midrule
Conditioning variables & $G,R_j,T_\ell$ & $G,R_j$ \\
Conditional channel mean & $\sqrt{\rho_{\mathrm t}\rho_{\mathrm r}}g+c_{\mathrm r}r+c_{\mathrm t}t_\ell$ & $\sqrt{\alpha_L}g+\sqrt{\rho_{\mathrm t}-\alpha_L}r$ \\
Conditional channel variance & $(1-\rho_{\mathrm t})(1-\rho_{\mathrm r})$ & $1-\rho_{\mathrm t}$ \\
Transmit-block functions & Products of port-wise CDFs or survival functions, averaged over $R_j$ & $L$-th powers of a common CDF or survival function, averaged over $R_j$ \\
Outer integration variables & $(\bm g_a,\bm t_a)$ & $\boldsymbol\tau_a$ (after circular symmetry) \\
Outer integration dimension & $2M(B_{\mathrm t}+N_{\mathrm t})$ & $MB_{\mathrm t}$ \\
\bottomrule
\end{tabular*}
\endgroup
\endgroup
\end{figure*}
\endgroup
\begin{figure*}[t]
\begingroup
\setlength{\abovedisplayskip}{0.5pt}
\setlength{\belowdisplayskip}{0.5pt}
\setlength{\abovedisplayshortskip}{0.5pt}
\setlength{\belowdisplayshortskip}{0.5pt}

\setcounter{eqFinalEprSaved}{\value{equation}}
\setcounter{equation}{\getrefnumber{eq:s2_gp_epr_conditional_sum}}
\begin{equation}
\sTwoMath{\begin{aligned}
P_{\mathrm c}^{\epr}(\gamma)
 &\approx\prod\nolimits_{a=1}^{B_{\mathrm r}}\frac1{N_{\mathrm{out}}}\sum\nolimits_{n=1}^{N_{\mathrm{out}}}
 \Biggl[\frac12+\frac1\pi\sum\nolimits_{d=1}^{N^\omega}\frac{w_d^\omega}{\omega_d}\operatorname{Im}\Biggl\{{e^{\jj\omega_d\eta_u}}
\left[\sum\nolimits_{h=1}^{N^s}w_h^se^{-\jj\omega_ds_h/\gamma}
 f_S^{\epr,\GH}(s_h\mid\boldsymbol\tau_{a,n}^{(u)})\right]\\
 &\qquad\times\prod\nolimits_{\substack{v=0\\v\ne u}}^{M-1}\left[\sum\nolimits_{i=1}^{N^{x,(v)}}w_i^{x,(v)}e^{\jj\omega_dx_i^{(v)}}
 f_{I_v}^{\epr,\GH}(x_i^{(v)}\mid\boldsymbol\tau_{a,n}^{(v)})\right]
 \Biggr\}\Biggr]^{J_a}.
\end{aligned}}
\label{eq:s2_gp_epr_sum}
\end{equation}
\par\vskip0.5pt\hrule height0.3pt\vskip1pt

\setcounter{equation}{\value{eqFinalEprSaved}}

\endgroup
\end{figure*}
\begin{figure*}[!t]
\begingroup
\setlength{\abovedisplayskip}{0.5pt}
\setlength{\belowdisplayskip}{0.5pt}
\setlength{\abovedisplayshortskip}{0.5pt}
\setlength{\belowdisplayshortskip}{0.5pt}
\setcounter{eqNonDesignatedSaved}{\value{equation}}
\setcounter{equation}{\getrefnumber{eq:s2_gp_epr_sum}}
\begin{equation}
\begin{aligned}
P_{\mathrm c}^{\mathrm{nd}}(\gamma)
&=\prod_{a=1}^{B_{\mathrm r}}\int_0^\infty\!\int_0^\infty
\frac{\widetilde r^{M-2}e^{-(r+\widetilde r)/2}}{2^M\Gamma(M-1)}
\Bigg\{Q_{M-1}\!\Biggl(\sqrt{\frac{\rho_{\mathrm r}\gamma\widetilde r}{(1-\rho_{\mathrm r})(\gamma+1)}},
\sqrt{\frac{\rho_{\mathrm r}r}{(1-\rho_{\mathrm r})(\gamma+1)}}\Biggr)-\frac{\exp\!\left[-\dfrac{\rho_{\mathrm r}(\gamma\widetilde r+r)}{2(1-\rho_{\mathrm r})(\gamma+1)}\right]}{(\gamma+1)^{M-1}}
\\
&\quad\times\sum\nolimits_{p=0}^{M-2}\sum\nolimits_{q=0}^{M-p-2}\frac{(M-1-p-q)_q}{q!}
\left(\frac{r}{\widetilde r}\right)^{(p+q)/2}
(\gamma+1)^p\gamma^{(q-p)/2}\times I_{p+q}\!\left(\frac{\rho_{\mathrm r}\sqrt{\gamma r\widetilde r}}{(1-\rho_{\mathrm r})(\gamma+1)}\right)\Bigg\}^{J_a}\dd r\dd\widetilde r.
\end{aligned}
\label{eq:s2_non_designated_op}
\end{equation}
\par\vskip0.5pt\hrule height0.3pt\vskip1pt
\setcounter{equation}{\value{eqNonDesignatedSaved}}
\endgroup
\end{figure*}
\paragraph{Conditional distributions of the desired and interference powers}
\sTwoPara{At fixed receive port $(a,j)$, let $S=S_{a,j}$ and $I_v=I_{a,j}^{(v)}$ denote the maximum desired-channel power gain and minimum interference-channel power gain on link $v\ne u$, respectively, over all transmit ports and blocks.}

\sTwoPara{Restoring block and link indices, let $g_{a,b}^{(v)}$ and $t_{a,b,\ell}^{(v)}$ denote realizations of $G_{a,b}^{(v)}$ and $T_{a,b,\ell}^{(v)}$, respectively, and write $\bm t_{a,b}^{(v)}=(t_{a,b,1}^{(v)},\ldots,t_{a,b,L_b}^{(v)})$. Each block function uses $L=L_b$, $g=g_{a,b}^{(v)}$, and $\bm t=\bm t_{a,b}^{(v)}$, with $v=u$ for the desired link. Across transmit blocks, collect these conditioning values as}
\begin{equation}
\pendingoldmath{{\bm g_{a}^{(v)}}=({g_{a,1}^{(v)}},\ldots,{g}_{a,B_{\mathrm t}}^{(v)}),\qquad
\bm t_{a}^{(v)}=(\bm t_{a,1}^{(v)},\ldots,\bm t_{a,B_{\mathrm t}}^{(v)}).}
\end{equation}
\sTwoPara{Given the shared components, multiplying the functions of independent transmit blocks gives the conditional CDF of $S$ and survival function of $I_v$:}
\begingroup%
\setlength{\abovedisplayskip}{0.5pt}%
\setlength{\belowdisplayskip}{0.5pt}%
\setlength{\abovedisplayshortskip}{0.5pt}%
\setlength{\belowdisplayshortskip}{0.5pt}%
\begin{equation}
\pendingoldmath{\begin{aligned}
F_S(s\mid{\bm g_{a}^{(u)}},\bm t_{a}^{(u)})
&=\prod\nolimits_{b=1}^{B_{\mathrm t}}\mbox{$\displaystyle F_{\max,L_b}(s\mid {g_{a,b}^{(u)}},\bm t_{a,b}^{(u)})$},\\
\overline F_{I_v}(x\mid{\bm g_{a}^{(v)}},\bm t_{a}^{(v)})
&=\prod\nolimits_{b=1}^{B_{\mathrm t}}\mbox{$\displaystyle \overline F_{\min,L_b}(x\mid {g_{a,b}^{(v)}},\bm t_{a,b}^{(v)})$}.
\end{aligned}}
\label{eq:s2_link_distributions}
\end{equation}
\endgroup

\begingroup
\setlength{\abovedisplayskip}{0.5pt}
\setlength{\belowdisplayskip}{0.5pt}
\setlength{\abovedisplayshortskip}{0.5pt}
\setlength{\belowdisplayshortskip}{0.5pt}
\sTwoPara{Differentiating~\eqref{eq:s2_link_distributions} gives the conditional PDFs of the desired power $S$ and interference power $I_v$ at receive port $(a,j)$:}
\begingroup%
\setlength{\abovedisplayskip}{0.5pt}%
\setlength{\belowdisplayskip}{0.5pt}%
\setlength{\abovedisplayshortskip}{0.5pt}%
\setlength{\belowdisplayshortskip}{0.5pt}%
\begin{equation}
\begin{aligned}
&f_S(s\mid{\bm g_{a}^{(u)}},\bm t_{a}^{(u)})=\sum\nolimits_{b=1}^{B_{\mathrm t}}\\&\quad\times\mbox{$\displaystyle f_{\max,L_b}(s\mid {g_{a,b}^{(u)}},\bm t_{a,b}^{(u)})$}\prod\nolimits_{\substack{c=1\\c\ne b}}^{B_{\mathrm t}}\mbox{$\displaystyle F_{\max,L_c}(s\mid {g_{a,c}^{(u)}},\bm t_{a,c}^{(u)})$},
\end{aligned}
\label{eq:s2_original_fS}
\end{equation}
\endgroup
\begingroup%
\setlength{\abovedisplayskip}{0.5pt}%
\setlength{\belowdisplayskip}{0.5pt}%
\setlength{\abovedisplayshortskip}{0.5pt}%
\setlength{\belowdisplayshortskip}{0.5pt}%
\begin{equation}
\begin{aligned}
&f_{I_v}(x\mid{\bm g_{a}^{(v)}},\bm t_{a}^{(v)})=\sum\nolimits_{b=1}^{B_{\mathrm t}}\\&\quad\times\mbox{$\displaystyle f_{\min,L_b}(x\mid {g_{a,b}^{(v)}},\bm t_{a,b}^{(v)})$}\prod\nolimits_{\substack{c=1\\c\ne b}}^{B_{\mathrm t}}\mbox{$\displaystyle \overline F_{\min,L_c}(x\mid {g_{a,c}^{(v)}},\bm t_{a,c}^{(v)})$}.
\end{aligned}
\label{eq:s2_original_fI}
\end{equation}
\endgroup

\paragraph{Conditional OP at {a} single receive port}
\sTwoPara{The PDFs in~\eqref{eq:s2_original_fS} and~\eqref{eq:s2_original_fI} give the conditional characteristic functions of $S$ and $I_v$ as}
\begingroup%
\setlength{\abovedisplayskip}{1.5pt}%
\setlength{\belowdisplayskip}{1.5pt}%
\setlength{\abovedisplayshortskip}{1.5pt}%
\setlength{\belowdisplayshortskip}{1.5pt}%
\begin{equation}
\pendingoldmath{\varphi_S(\omega\mid{\bm g_{a}^{(u)}},\bm t_{a}^{(u)})=\int_0^\infty e^{\jj\omega s}f_S(s\mid{\bm g_{a}^{(u)}},\bm t_{a}^{(u)})\dd s,}
\label{eq:s2_gp_desired_cf}
\end{equation}
\endgroup
\begingroup%
\setlength{\abovedisplayskip}{1.5pt}%
\setlength{\belowdisplayskip}{1.5pt}%
\setlength{\abovedisplayshortskip}{1.5pt}%
\setlength{\belowdisplayshortskip}{1.5pt}%
\begin{equation}
\pendingoldmath{\varphi_v(\omega\mid{\bm g_{a}^{(v)}},\bm t_{a}^{(v)})=\int_0^\infty e^{\jj\omega x}f_{I_v}(x\mid{\bm g_{a}^{(v)}},\bm t_{a}^{(v)})\dd x.}
\label{eq:s2_CS}
\end{equation}
\endgroup
\sTwoPara{Let $I_\Sigma=\sum_{\substack{v=0\\v\ne u}}^{M-1}I_v$ and collect its conditioning values as $\bm g_{a,\mathrm I}=(\bm g_a^{(v)})_{v\ne u}$ and $\bm t_{a,\mathrm I}=(\bm t_a^{(v)})_{v\ne u}$. Link independence gives the conditional characteristic function of $I_\Sigma$ as}
\begingroup%
\setlength{\abovedisplayskip}{1.5pt}%
\setlength{\belowdisplayskip}{1.5pt}%
\setlength{\abovedisplayshortskip}{1.5pt}%
\setlength{\belowdisplayshortskip}{1.5pt}%
\begin{equation}
\pendingoldmath{\varphi_{I_\Sigma}(\omega\mid{\bm g_{a,\mathrm I}},\bm t_{a,\mathrm I})
=\prod_{\substack{v=0\\v\ne u}}^{M-1}\varphi_v(\omega\mid{\bm g_{a}^{(v)}},\bm t_{a}^{(v)}).}
\label{eq:s2_transform_product}
\end{equation}
\endgroup
\sTwoPara{Collect the conditioning values of all links as $\bm g_a=(\bm g_a^{(u)},\bm g_{a,\mathrm I})$ and $\bm t_a=(\bm t_a^{(u)},\bm t_{a,\mathrm I})$. The conditional OP is}
\begingroup%
\setlength{\abovedisplayskip}{1.5pt}%
\setlength{\belowdisplayskip}{1.5pt}%
\setlength{\abovedisplayshortskip}{1.5pt}%
\setlength{\belowdisplayshortskip}{1.5pt}%
{\begin{equation}
\pendingoldmath{p(\gamma\mid{\bm g_a},\bm t_a)
=\Pr(S<\gamma(I_\Sigma+\eta_u)\mid{\bm g_a},\bm t_a),\qquad \gamma>0.}
\label{eq:s2_row}
\end{equation}}
\endgroup
\par
\endgroup
\setstretch{1}
\setlength{\parskip}{0.3pt}
\setlength{\abovedisplayskip}{3.3pt}
\setlength{\belowdisplayskip}{3.3pt}
\setlength{\abovedisplayshortskip}{3.3pt}
\setlength{\belowdisplayshortskip}{3.3pt}
\sTwoPara{{{The outage event is $I_\Sigma+\eta_u-S/\gamma>0$. Conditional independence of $S$ and $I_\Sigma$ gives its characteristic function as}}}
{\begin{equation}
\begin{aligned}
&H(\omega;\gamma\mid{\bm g_a},\bm t_a)
\\&=e^{\jj\omega\eta_u}\varphi_S(-\omega/\gamma\mid{\bm g_{a}^{(u)}},\bm t_{a}^{(u)})
\prod_{\substack{v=0\\v\ne u}}^{M-1}\varphi_v(\omega\mid{\bm g_{a}^{(v)}},\bm t_{a}^{(v)}).
\end{aligned}
\label{eq:s2_gp_difference_cf}
\end{equation}}
\sTwoPara{The conditional distribution of {$I_\Sigma+\eta_u-S/\gamma$} is continuous at zero, so Gil--Pelaez (GP) inversion~\cite{GilPelaez1951} of $H$ gives the conditional OP at $(a,j)$:}
\begin{equation}
\pendingoldmath{p(\gamma\mid{\bm g_a},\bm t_a)
=\frac12+\frac1\pi\int_0^\infty
\frac{\operatorname{Im}H(\omega;\gamma\mid{\bm g_a},\bm t_a)}{\omega}\dd\omega.}
\label{eq:s2_gp_probability}
\end{equation}

\paragraph{Integral expression for the OP}
\sTwoPara{Given $(\bm g_a,\bm t_a)$, the remaining components $R_{a,b,j}^{(v)}$ and $W_{a,b,j,\ell}^{(v)}$ are independent across receive ports. The {SINRs} within block $a$ are therefore conditionally independent and identically distributed (i.i.d.), giving conditional block OP $p(\gamma\mid\bm g_a,\bm t_a)^{J_a}$. Averaging over the shared components and multiplying across independent receive blocks gives the designated receiver's OP:}
\begin{equation}
\begin{aligned}
&P_{\mathrm c}(\gamma)=\prod\nolimits_{a=1}^{B_{\mathrm r}}
\int_{\mathbb C^{MB_{\mathrm t}}}\int_{\mathbb C^{MN_{\mathrm t}}}
p(\gamma\mid\bm g_a,\bm t_a)^{J_a}\\
&\quad\times\prod\nolimits_{v=0}^{M-1}\prod\nolimits_{b=1}^{B_{\mathrm t}}
\left[\frac{e^{-|g_{a,b}^{(v)}|^2}}{\pi}
\prod\nolimits_{\ell=1}^{L_b}\frac{e^{-|t_{a,b,\ell}^{(v)}|^2}}{\pi}\right]
\dd\bm g_a\,\dd\bm t_a,
\end{aligned}
\label{eq:s2_exact_average}
\end{equation}

\noindent where $\dd\bm g_a\,\dd\bm t_a$ denotes integration over the real and imaginary parts of the components.

\sTwoPara{Substituting~\eqref{eq:s2_gp_probability} into~\eqref{eq:s2_exact_average} gives the OP integral in~\eqref{eq:s2_gp_original_op}.}
\addtocounter{equation}{1}

\paragraph{Finite-sum expression for the OP}
\sTwoPara{We evaluate~\eqref{eq:s2_gp_original_op} by finite sums over shared components, channel power gains, and frequency. For the outer integral, let $(\bm g_{a,n},\bm t_{a,n})_{n=1}^{N_{\mathrm{out}}}$ be scrambled Sobol points transformed to the joint distribution of independent $\CN(0,1)$ components, with equal weights $1/N_{\mathrm{out}}$~\cite{Joe2008Sobol}. Their link-$v$ components are $\bm g_{a,n}^{(v)}$ and $\bm t_{a,n}^{(v)}$.}
\sTwoPara{{At each outer point, we evaluate} $H$ {in}~\eqref{eq:s2_gp_difference_cf} {using the conditional characteristic-function approximations in Appendix}~\ref{app:coord_quadrature}. For the frequency integral in~\eqref{eq:s2_gp_probability}, composite Gauss--Legendre quadrature on $[0,\Omega]$ with nodes and weights $(\omega_d,w_d^\omega)_{d=1}^{N^\omega}$ gives}
\begin{equation}
\begin{aligned}
p(\gamma\mid\bm g_{a,n},\bm t_{a,n})\approx\frac12+\frac1\pi\sum_{d=1}^{N^\omega}\frac{w_d^\omega}{\omega_d}\operatorname{Im}H(\omega_d;\gamma\mid\bm g_{a,n},\bm t_{a,n}).
\end{aligned}
\label{eq:s2_gp_conditional_sum}
\end{equation}
\sTwoPara{\leavevmode\label{layoutstart:67}Averaging the $J_a$-th power of the conditional OP in~\eqref{eq:s2_gp_conditional_sum} over the outer points and multiplying across receive blocks gives the designated receiver's finite-sum OP in~\eqref{eq:s2_gp_original_sum}.}\label{layoutintro:67}

\addtocounter{equation}{1}

\par
\endgroup
\setstretch{1}
\setlength{\parskip}{0pt}
\begingroup
\setstretch{1}
\setlength{\parskip}{0.3pt}
\thinmuskip=2mu
\medmuskip=3mu
\thickmuskip=4mu
\setlength{\jot}{0pt}
\setlength{\abovedisplayskip}{2.9pt}
\setlength{\belowdisplayskip}{2.9pt}
\setlength{\abovedisplayshortskip}{2.9pt}
\setlength{\belowdisplayshortskip}{2.9pt}

\subsubsection{EPR Approximation}
\mbox{}\par

\sTwoPara{{Table}~\ref{tab:s2_epr_comparison} {summarizes the model differences. For an EPR block pair on link $v$, fix receive port $(a,j)$, let $L$ denote the transmit-port count, and omit block indices. Given $G=g,R_j=r$, the channel powers are i.i.d., with conditional CDF and PDF in Appendix}~\ref{app:elr2}, \eqref{eq:lr1_epr_power_cdf_pdf}. {Averaging the $L$-th powers of the CDF and survival function over $R_j$ gives}}
\begin{equation}
\sTwoMath{F_{\max,L}^{\epr}(x\mid g)
 =\int_{\mathbb C}\frac{e^{-|r|^2}}{\pi}\bigl[F_{|\widetilde h_{j,\ell}^{(v)}|^2}^{\epr}(x\mid g,r)\bigr]^L\dd^2r,}
\label{eq:s2_epr_FS}
\end{equation}
\begin{equation}
\sTwoMath{\overline F_{\min,L}^{\epr}(x\mid g)
 =\int_{\mathbb C}\frac{e^{-|r|^2}}{\pi}\bigl[1-F_{|\widetilde h_{j,\ell}^{(v)}|^2}^{\epr}(x\mid g,r)\bigr]^L\dd^2r.}
\label{eq:s2_epr_SF}
\end{equation}
\par\Needspace{5\baselineskip}
\sTwoPara{{The corresponding block PDFs follow by differentiation. We set} $L=L_b$ {and} $g=g_{a,b}^{(v)}$, {and substitute these EPR block functions into}~\eqref{eq:s2_link_distributions}--\eqref{eq:s2_CS}. {Conditioning on} $\bm g_a^{(v)}$ {then gives} $\varphi_S^{\epr}$ {and} $\varphi_v^{\epr}$.}

\sTwoPara{Let $\bm g_a$ collect the conditioning values of all links and $I_\Sigma=\sum_{v\ne u}I_v$. Link independence gives the conditional characteristic function of {$I_\Sigma+\eta_u-S/\gamma$} as}
\begingroup
\setlength{\abovedisplayskip}{0.5pt}
\setlength{\belowdisplayskip}{0pt}
\setlength{\abovedisplayshortskip}{0.5pt}
\setlength{\belowdisplayshortskip}{0pt}
\begin{equation}
\begin{aligned}
&H^{\epr}(\omega;\gamma\mid\bm g_a)\\&={e^{\jj\omega\eta_u}}\varphi_S^{\epr}(-\omega/\gamma\mid\bm g_a^{(u)})\prod_{\substack{v=0\\v\ne u}}^{M-1}\varphi_v^{\epr}(\omega\mid\bm g_a^{(v)}).
\end{aligned}
\label{eq:s2_epr_difference_cf}
\end{equation}
\endgroup
\sTwoPara{{GP inversion in~\mbox{\eqref{eq:s2_gp_probability}} gives the conditional OP at $(a,j)$:}}
\begingroup
\setlength{\abovedisplayskip}{0.5pt}
\setlength{\belowdisplayskip}{0.5pt}
\setlength{\abovedisplayshortskip}{0.5pt}
\setlength{\belowdisplayshortskip}{0.5pt}
\begin{equation}
\sTwoMath{p^{\epr}(\gamma\mid\bm g_a)=\frac12+\frac1\pi\int_0^\infty\frac{\operatorname{Im}H^{\epr}(\omega;\gamma\mid\bm g_a)}{\omega}\dd\omega.}
\label{eq:s2_gp_epr_probability}
\end{equation}
\endgroup
\begingroup
\setlength{\parskip}{0pt}

\endgroup
\paragraph{{Integral and finite-sum expressions for the OP}}
\sTwoPara{Given $\bm g_a$, the {SINRs} in receive block $a$ are i.i.d., giving conditional block OP $[p^{\epr}(\gamma\mid\bm g_a)]^{J_a}$.}
\sTwoPara{By circular symmetry, as in~\eqref{eq:s1epr_block_radial}, the conditional OP depends on $\bm g_a$ only through $\tau_{a,b}^{(v)}=|g_{a,b}^{(v)}|$. Collect these amplitudes as $\boldsymbol\tau_a^{(v)}=(\tau_{a,b}^{(v)})_{b=1}^{B_{\mathrm t}}$ and $\boldsymbol\tau_a=(\boldsymbol\tau_a^{(v)})_{v=0}^{M-1}$. We evaluate the conditional functions at $\bm g_a=\boldsymbol\tau_a$.}
\sTwoPara{Averaging over the amplitudes with the PDF in~\eqref{eq:s1_G_magnitude_pdf} and multiplying across independent receive blocks gives the designated receiver's OP. Substituting~\eqref{eq:s2_gp_epr_probability} yields}
\begingroup
\thinmuskip=1mu
\medmuskip=2mu
\thickmuskip=2mu
\setlength{\abovedisplayskip}{0.5pt}
\setlength{\belowdisplayskip}{0pt}
\setlength{\abovedisplayshortskip}{0.5pt}
\setlength{\belowdisplayshortskip}{0pt}
\setlength{\jot}{0pt}
\begin{equation}
\begin{aligned}
&P_{\mathrm c}^{\epr}(\gamma)=\prod_{a=1}^{B_{\mathrm r}}\int_{\mathbb R_+^{M B_{\mathrm t}}}\!\left[\frac12+\frac1\pi\int_0^\infty
\frac{\operatorname{Im}H^{\epr}(\omega;\gamma\mid\boldsymbol\tau_a)}{\omega}\dd\omega\right]^{J_a}\\
&\quad\times\prod\nolimits_{v=0}^{M-1}\prod\nolimits_{b=1}^{B_{\mathrm t}}2\tau_{a,b}^{(v)}e^{-(\tau_{a,b}^{(v)})^2}\dd\boldsymbol\tau_a.
\end{aligned}
\label{eq:s2_gp_epr_op}
\end{equation}
\endgroup

\begingroup
\setlength{\parskip}{0pt}

\endgroup
\sTwoPara{We apply the finite-sum procedure in Appendix~\ref{app:coord_quadrature} to~\eqref{eq:s2_gp_epr_op}. For the outer integral, use scrambled Sobol points $\{\boldsymbol\tau_{a,n}\}_{n=1}^{N_{\mathrm{out}}}$ transformed to the joint amplitude distribution with equal weights $1/N_{\mathrm{out}}$. Their link-$v$ components are $\boldsymbol\tau_{a,n}^{(v)}$.}

\par
\endgroup

\label{layoutstart:83}
\begingroup
\setlength{\abovedisplayskip}{1pt}
\setlength{\belowdisplayskip}{1pt}
\setlength{\abovedisplayshortskip}{1pt}
\setlength{\belowdisplayshortskip}{1pt}
\setlength{\jot}{0pt}

\endgroup

\begin{figure*}[t]
\centering
\begin{minipage}[t]{\dimexpr(\textwidth-\columnsep)/2\relax}
\centering
\includegraphics[width=0.90\linewidth,height=0.657500\linewidth,keepaspectratio]{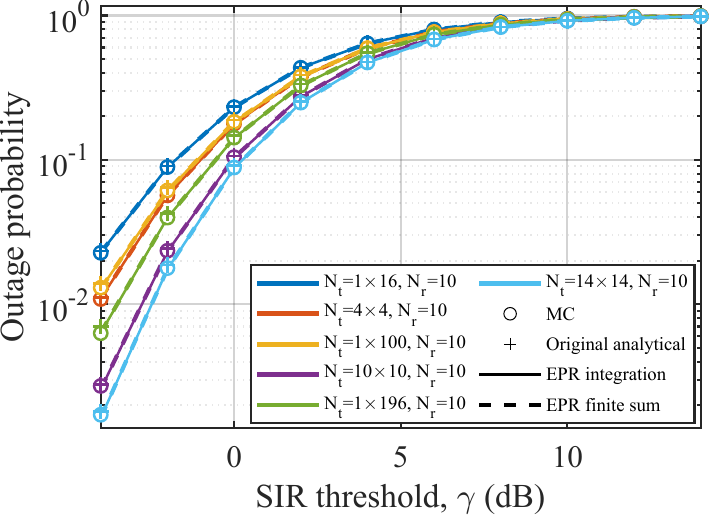}
\caption{{Desired-link-based selection, $M=3$, $N_{\mathrm r}=10$. Transmit aperture $0.475\lambda$ (linear) or $0.475\lambda\times0.475\lambda$ (planar), receive aperture $1\lambda$.}}
\label{fig:s1_nt}
\end{minipage}
\hfill
\begin{minipage}[t]{\dimexpr(\textwidth-\columnsep)/2\relax}
\centering
\includegraphics[width=0.90\linewidth,height=0.657500\linewidth,keepaspectratio]{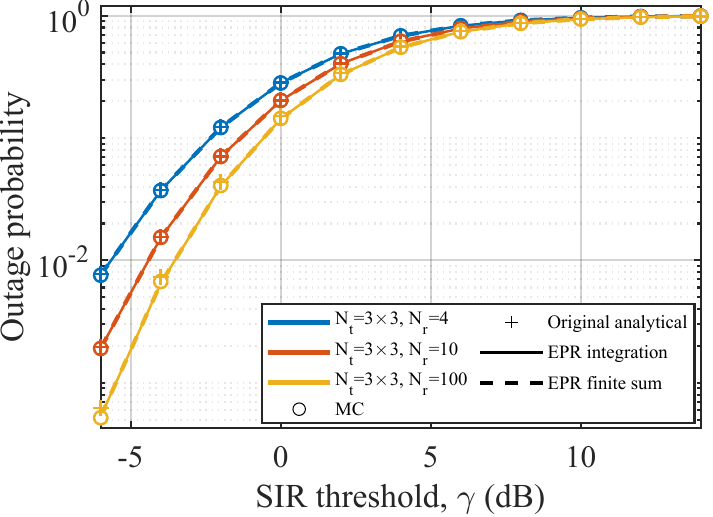}
\caption{{Desired-link-based selection, $M=3$, $3\times3$ transmit layout. Transmit aperture $0.35\lambda\times0.35\lambda$, receive aperture $0.85\lambda$.}}
\label{fig:s1_nr}
\end{minipage}
\par\vspace{3pt}
\begin{minipage}[t]{\dimexpr(\textwidth-\columnsep)/2\relax}
\centering
\includegraphics[width=0.90\linewidth,height=0.657500\linewidth,keepaspectratio]{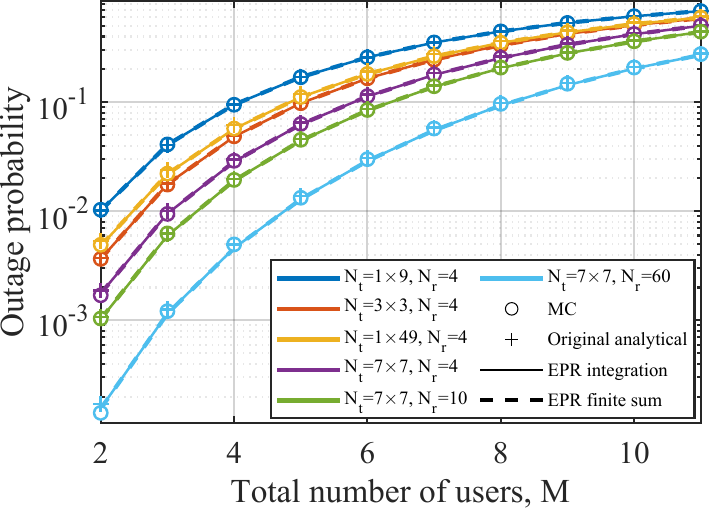}
\caption{{Desired-link-based selection, $\gamma=-5$~dB. Transmit aperture $0.35\lambda$ (linear) or $0.35\lambda\times0.35\lambda$ (planar), receive aperture $0.8\lambda$.}}
\label{fig:s1_m}
\end{minipage}
\hfill
\begin{minipage}[t]{\dimexpr(\textwidth-\columnsep)/2\relax}
\centering
\includegraphics[width=0.90\linewidth,height=0.657500\linewidth,keepaspectratio]{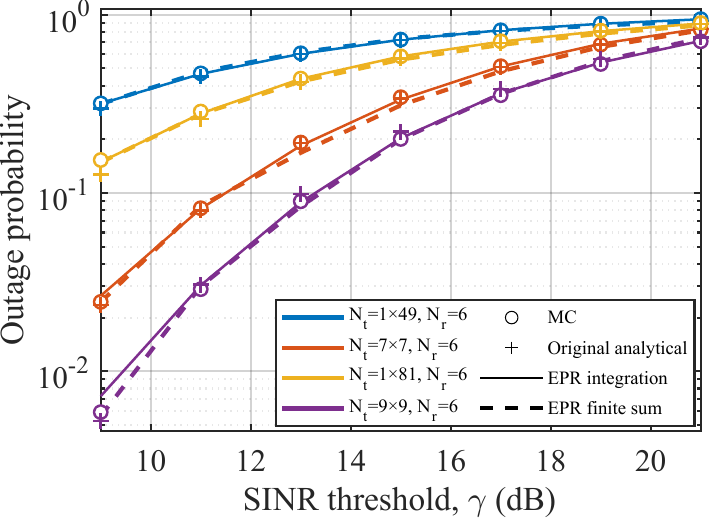}
\caption{{Coordinated port selection, designated-receiver OP, $M=3$, $N_{\mathrm r}=6$, $\sigma_{z,u}^{2}=-80$~dBm. Transmit aperture $0.55\lambda$ (linear) or $0.55\lambda\times0.55\lambda$ (planar), receive aperture $0.5\lambda$.}}
\label{fig:s2_tx}
\end{minipage}
\end{figure*}
\sTwoPara{{Using the EPR characteristic-function approximations in Appendix}~\ref{app:coord_quadrature} and the frequency quadrature in~\eqref{eq:s2_gp_conditional_sum} gives the conditional OP at $(a,j)$:}
\begin{equation}
\begin{aligned}
&p^{\epr}(\gamma\mid\boldsymbol\tau_{a,n})\approx\frac12+\frac1\pi\sum\nolimits_{d=1}^{N^\omega}\\
&\quad\times\frac{w_d^\omega}{\omega_d}
\operatorname{Im}H^{\epr}(\omega_d;\gamma\mid\boldsymbol\tau_{a,n}).
\end{aligned}
\label{eq:s2_gp_epr_conditional_sum}
\end{equation}
\sTwoPara{\leavevmode\label{layoutstart:86}Averaging the $J_a$-th power of the conditional OP in~\eqref{eq:s2_gp_epr_conditional_sum} over the outer points and multiplying across receive blocks gives the designated receiver's finite-sum OP in~\eqref{eq:s2_gp_epr_sum}.}\label{layoutintro:86}

\addtocounter{equation}{1}

\subsubsection{{Non-Designated Receivers}}
\mbox{}\par
\sTwoPara{For a non-designated receiver $u'$ under the original model, coordination fixes the RRH transmit ports. {Following the interference-limited model in}~\cite{Ramirez2024Block}{, we neglect receiver noise and maximize its SIR through receive-port selection.}}
\par\penalty0 

\begin{lemma}\label{lem:non_designated}
{For }$M\ge2${ and equal average received powers from all RRHs, the OP of a non-designated receiver under coordinated port selection is }$P_{\mathrm c}^{\mathrm{nd}}(\gamma)${ in}~\eqref{eq:s2_non_designated_op}{. The superscript }$\mathrm{nd}${ denotes a non-designated receiver.}\label{layoutintro:87}
\end{lemma}
\addtocounter{equation}{1}

\begin{IEEEproof}
{Transmit-port choices depend only on the designated receiver's channels. Their independence from the channels to $u'$ preserves the common receive-channel vector distribution in}~\eqref{eq:full_channel}. {Hence, $u'$ follows the fixed-transmit-antenna, FAS-receiver model in}~\cite{Ramirez2024Block}{, with OP independent of $N_{\mathrm t}$ and transmit layout. Given shared components, within-block SIRs are i.i.d. Averaging the single-port conditional OP raised to $J_a$ and multiplying across independent receive blocks gives}~\eqref{eq:s2_non_designated_op}, {by}~\cite[Lemma~2]{Ramirez2024Block} {with $U=M$, $\mu^2=\rho_{\mathrm r}$, and block sizes $J_a$.}
\end{IEEEproof}

\par\indent {In}~\eqref{eq:s2_non_designated_op}{, $r$ and $\widetilde r$ are the scaled shared powers of the desired link and aggregate interference in a receive block. They follow independent chi-squared distributions with $2$ and $2(M-1)$ degrees of freedom, respectively. Here, $(a)_q$ denotes the Pochhammer symbol, $Q_{M-1}$ denotes the Marcum $Q$-function of order $M-1$, and $I_\nu$ denotes the modified Bessel function of the first kind of order $\nu$.}

\sTwoPara{{Non-designated receivers with identical channel statistics, average received powers, and receive-block configurations have the same OP }$P_{\mathrm c}^{\mathrm{nd}}(\gamma)${.}}

\setlength{\floatsep}{2pt plus 1pt minus 1pt}
\setlength{\textfloatsep}{4pt plus 2pt minus 1pt}

\begin{figure*}[t]
\centering
\begin{minipage}[t]{\dimexpr(\textwidth-\columnsep)/2\relax}
\centering
\includegraphics[width=0.90\linewidth,height=0.657500\linewidth,keepaspectratio]{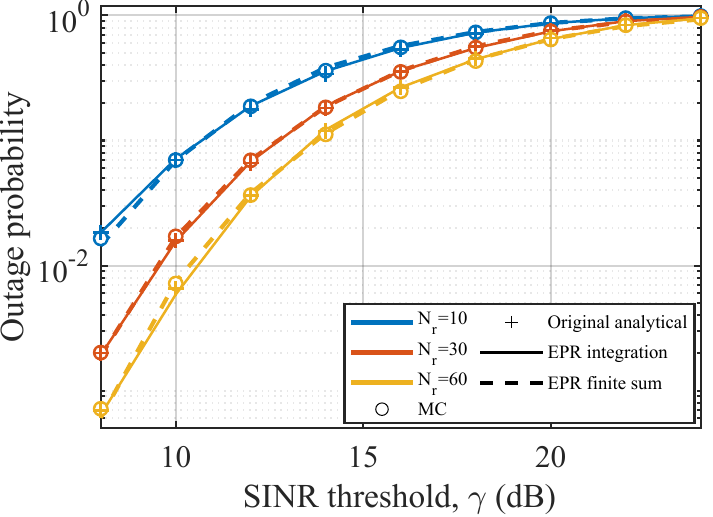}
\caption{{Coordinated port selection, designated-receiver OP, $M=3$, $1\times16$ transmit layout, $\sigma_{z,u}^{2}=-80$~dBm. Transmit aperture $1.5\lambda$, receive aperture $1.25\lambda$.}}
\label{fig:s2_rx}
\end{minipage}
\hfill
\begin{minipage}[t]{\dimexpr(\textwidth-\columnsep)/2\relax}
\centering
\includegraphics[width=0.90\linewidth,height=0.657500\linewidth,keepaspectratio]{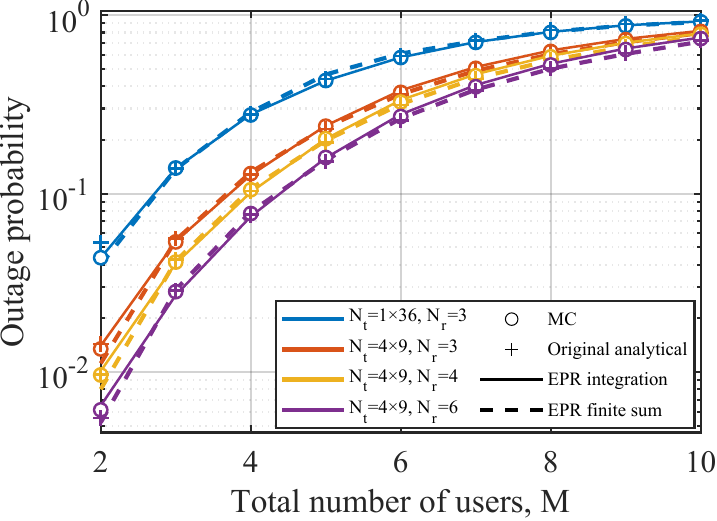}
\caption{Coordinated port selection, designated-receiver OP, $\gamma=12$~dB, $\sigma_{z,u}^{2}=-80$~dBm. Transmit aperture $3.75\lambda$ (linear) or $1.25\lambda\times1.25\lambda$ (planar), receive aperture $0.3\lambda$.}
\label{fig:s2_users}
\end{minipage}
\end{figure*}
\begin{figure}[!t]
\centering
\includegraphics[width=0.90\linewidth,height=0.657500\linewidth,keepaspectratio]{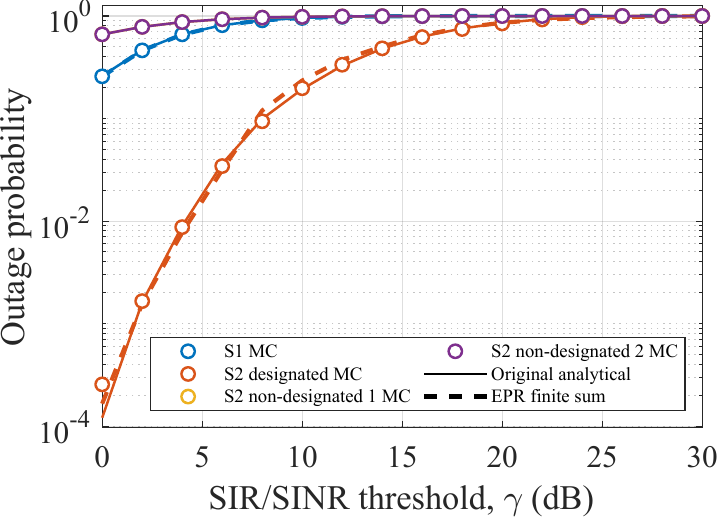}
\caption{{Per-receiver OP, $M=3$, $7\times7$ transmit layout, $N_{\mathrm r}=4$, designated-receiver noise $\sigma_{z,u}^{2}=-80.36$~dBm. Transmit aperture $0.45\lambda\times0.55\lambda$, receive aperture $0.25\lambda$.}}
\label{fig:s1s2_fairness}
\end{figure}

\begingroup
\setstretch{1}
\setlength{\parskip}{0.3pt}
\thinmuskip=2mu
\medmuskip=3mu
\thickmuskip=4mu

\section{Numerical Results}
\label{sec:numerical}
\subsection{{Parameter Settings}}

\begingroup
Links are independent and statistically identical, with unit average channel power and equal average received powers. Ports are uniformly spaced by $W\lambda/(n-1)$ along each dimension with $n>1$ ports and aperture $W\lambda$. Captions give apertures and fixed conditions.
Unless otherwise specified, $P=0.1$~W, $d=100$~m, $\alpha=4$, and $\rho_{\mathrm t}=\rho_{\mathrm r}=0.97$.
\endgroup

\subsection{{Performance Validation and Evaluation}}
In Figs.~\ref{fig:s1_nt}--\ref{fig:s2_users}, open circles and plus markers denote original-model Monte Carlo and analytical results. Solid and dashed curves denote EPR integral and finite-sum results. In Fig.~\ref{fig:s1s2_fairness}, open circles denote Monte Carlo (MC) results, solid curves denote original-model analytical results, and dashed curves denote EPR finite-sum results. {The EPR finite sums are shown for desired-link-based selection and the designated receiver. For both non-designated receivers, the solid curves give the common original-model OP} in~\eqref{eq:s2_non_designated_op}.

{Fig.}~\ref{fig:s1_nt}{ shows that under desired-link-based selection, OP increases with the SIR threshold, while planar transmit layouts and more ports generally lower OP. The analytical and EPR results closely follow the MC results. At $\gamma=0$ dB, the MC OP decreases from $0.2315$ for $1\times16$ to $0.1779$ for $4\times4$. With the planar aperture fixed, expanding the layout to $10\times10$ and $14\times14$ further lowers OP to $0.1043$ and $0.0884$, respectively, showing a smaller additional benefit at the higher port count.}

{Fig.}~\ref{fig:s1_nr}{ shows that increasing the receive-port count lowers OP under desired-link-based selection, while OP increases with the SIR threshold. With the $3\times3$ transmit layout and receive aperture fixed, the MC OP at $\gamma=0$ dB decreases from $0.2816$ to $0.2029$ and $0.1446$ as $N_{\mathrm r}$ increases from 4 to 10 and 100, respectively. Additional receive ports provide more candidate port pairs for selecting a stronger desired channel.}

{Fig.}~\ref{fig:s1_m}{ shows that OP increases with $M$ under desired-link-based selection as additional RRHs introduce cochannel interference. Planar transmit layouts and more receive ports retain their OP advantages. At $M=6$, the MC OP decreases from $0.1814$ for $1\times49$ to $0.1136$ for $7\times7$, both with $N_{\mathrm r}=4$. Keeping the $7\times7$ transmit layout, increasing $N_{\mathrm r}$ to 10 and 60 further lowers OP to $0.0849$ and $0.0301$, respectively.}

{Fig.}~\ref{fig:s2_tx}{ shows that under coordinated port selection, the designated receiver's OP increases with the SINR threshold for all four transmit layouts. At $\gamma=15$ dB, the $7\times7$ planar layout yields an MC OP of $0.3441$, compared with $0.7246$ for the $1\times49$ linear layout at the same port count. Increasing the planar port count from 49 to 81 within the same aperture further lowers the OP to $0.2008$ for the $9\times9$ layout.}

{Fig.}~\ref{fig:s2_rx}{ shows that under coordinated port selection, the designated receiver's OP increases with the SINR threshold for all receive-port counts. With the $1\times16$ transmit layout and receive aperture fixed, increasing $N_{\mathrm r}$ lowers OP across the threshold range. } {At $\gamma=14$ dB, the MC OP is $0.3617$, $0.1841$ and $0.1121$ for $N_{\mathrm r}=10,30,60$, respectively.}

Fig.~\ref{fig:s2_users} shows that under coordinated port selection, the designated receiver's OP increases with $M$ for all four configurations. At $M=6$, the $4\times9$ planar transmit layout yields an MC OP of $0.3694$, compared with $0.5793$ for the $1\times36$ linear layout, both with $N_{\mathrm r}=3$. Keeping the planar transmit layout and receive aperture fixed, increasing $N_{\mathrm r}$ to 4 and 6 further lowers OP to $0.3260$ and $0.2706$, respectively.

{Fig.}~\ref{fig:s1s2_fairness}{ compares per-receiver OPs under the two selection strategies. OP increases with the threshold, and desired-link-based selection gives all receivers the same OP owing to statistical symmetry. Coordinated port selection lowers the designated receiver's OP while raising those of the non-designated receivers. At $\gamma=4$ dB, the MC OP is $0.6620$ under desired-link-based selection, compared with $0.0087$ for the designated receiver and approximately $0.8726$ for each non-designated receiver under coordination. The other RRHs select transmit ports to suppress interference at the designated receiver, sacrificing their own desired-link selection gain.}

\par
\endgroup\section{Conclusion}
{This paper analyzed the outage performance of dual-side FAMA under desired-link-based and coordinated port selection. OP expressions were derived with a block-correlated channel model, with an EPR approximation reducing the integration dimension. {Numerical results showed that planar transmit layouts and larger port sets improved outage performance, whereas more cochannel RRH--receiver pairs increased the OP.} Coordinated selection lowered the designated {receiver}'s OP at the expense of non-designated {receivers}, highlighting the tradeoff between individual-{receiver} performance and fairness.}
\appendices
\section{Proof of Proposition~\ref{prop:epr_consistency}}
\label{app:epr_consistency}
\begingroup

Let $\beta=\rho_{\mathrm r}(1-\rho_{\mathrm t})$, so that $\delta_L=\beta/\sqrt L$. {Independence of the Gaussian components in}~\eqref{eq:common_epr_channel} {establishes}~\eqref{eq:epr_preserved_statistics} {through the following identities}
\begin{align}
\E|\widetilde h_{a,b,j,\ell}^{(v)}|^2
&=\alpha_L+(\rho_{\mathrm t}-\alpha_L)+(1-\rho_{\mathrm t})=1,\notag\\[1pt]
\mbox{$\displaystyle\E[\widetilde h_{a,b,j,\ell}^{(v)}\widetilde h_{a,b,j,m}^{(v)*}]$}
&=\alpha_L+(\rho_{\mathrm t}-\alpha_L)=\rho_{\mathrm t},\qquad \ell\ne m.
\end{align}

{Within a block pair on link $v$, distinct receive-port channel vectors share only $G_{a,b}^{(v)}$, giving the cross-covariance matrix}
\begin{equation}
\widetilde{\bm C}_L=\alpha_L\bm1_L\bm1_L^{\mathsf H}.
\end{equation}
{With} $\alpha_L=\rho_{\mathrm r}\rho_{\mathrm t}+\delta_L$, {we obtain}
\begin{align}
\|\bm C_L-\widetilde{\bm C}_L\|_F^2
&=\|\beta\bm I_L-\delta_L\bm1_L\bm1_L^{\mathsf H}\|_F^2\notag\\
&=2\beta^2(L-\sqrt L),\notag\\
\|\bm C_L\|_F^2
&=\rho_{\mathrm r}^2[L+L(L-1)\rho_{\mathrm t}^2].
\end{align}
{The square root of their ratio gives~\mbox{\eqref{eq:common_epr_cov_error}}. For continuous $L\ge1$, the squared normalized error has derivative with the sign of}
\begin{equation}
\mbox{$\displaystyle
 g(L)=1-\rho_{\mathrm t}^2+3\rho_{\mathrm t}^2L-2\rho_{\mathrm t}^2L^{3/2}.
$}
\end{equation}
{For fixed $0<\rho_{\mathrm t}<1$, $g(1)=1$ and $g'(L)=3\rho_{\mathrm t}^2(1-\sqrt L)<0$ for $L>1$, with $g(L)\to-\infty$. The error first increases and then decreases, with $O(L^{-1/2})$ decay from~\mbox{\eqref{eq:common_epr_cov_error}}.}

{Finally, consider the fully correlated limit for fixed finite block sizes. As $(\rho_{\mathrm t},\rho_{\mathrm r})\to(1,1)$, \eqref{eq:full_channel} yields}
\begin{equation}
\E|h_{a,b,j,\ell}^{(v)}-G_{a,b}^{(v)}|^2=2\bigl(1-\sqrt{\rho_{\mathrm t}\rho_{\mathrm r}}\bigr)\longrightarrow0.
\end{equation}
{Since} $\alpha_L\to1$ {and} $\rho_{\mathrm t}-\alpha_L\to0${, the EPR channel satisfies}
\begin{equation}
\E|\widetilde h_{a,b,j,\ell}^{(v)}-G_{a,b}^{(v)}|^2
=2(1-\sqrt{\alpha_L})\longrightarrow0.
\end{equation}
The maximum power therefore converges in probability to $|G_{a,b}^{(v)}|^2$ under both models. Since $G_{a,b}^{(v)}\sim\CN(0,1)$, the limiting CDFs for $s\ge0$ are
\begin{equation}
\begin{aligned}
\Pr\!\left\{\max\nolimits_{j,\ell}|h_{a,b,j,\ell}^{(v)}|^2\le s\right\}&\longrightarrow 1-e^{-s},\\
\Pr\!\left\{\max\nolimits_{j,\ell}|\widetilde h_{a,b,j,\ell}^{(v)}|^2\le s\right\}&\longrightarrow 1-e^{-s}.
\end{aligned}
\end{equation}
\endgroup

\begin{figure*}[t]
\begingroup
\setcounter{eqS2BlockSaved}{\value{equation}}
\setcounter{equation}{\getrefnumber{eq:lr1_epr_power_cdf_pdf}}
\begin{equation}
\pendingoldmath{\begin{aligned}
F_{\max,L}^{\GH}(x\mid {g},\bm t)&=\sum\nolimits_{p=1}^{N_{\mathrm{GH}}}\sum\nolimits_{q=1}^{N_{\mathrm{GH}}}\frac{\omega_p^{\GH}\omega_q^{\GH}}{\pi}\prod\nolimits_{m=1}^{L}F_{|h_{j,m}^{(v)}|^2}(x\mid {g},x_p+\jj x_q,t_m),\\
\overline F_{\min,L}^{\GH}(x\mid {g},\bm t)&=\sum\nolimits_{p=1}^{N_{\mathrm{GH}}}\sum\nolimits_{q=1}^{N_{\mathrm{GH}}}\frac{\omega_p^{\GH}\omega_q^{\GH}}{\pi}\prod\nolimits_{m=1}^{L}(1-F_{|h_{j,m}^{(v)}|^2}(x\mid {g},x_p+\jj x_q,t_m)),\\
f_{\max,L}^{\GH}(x\mid {g},\bm t)&=\sum\nolimits_{p=1}^{N_{\mathrm{GH}}}\sum\nolimits_{q=1}^{N_{\mathrm{GH}}}\frac{\omega_p^{\GH}\omega_q^{\GH}}{\pi}\sum\nolimits_{m=1}^{L}f_{|h_{j,m}^{(v)}|^2}(x\mid {g},x_p+\jj x_q,t_m)\,\prod\nolimits_{\substack{\ell=1\\\ell\ne m}}^{L}F_{|h_{j,\ell}^{(v)}|^2}(x\mid {g},x_p+\jj x_q,t_\ell),\\
f_{\min,L}^{\GH}(x\mid {g},\bm t)&=\sum\nolimits_{p=1}^{N_{\mathrm{GH}}}\sum\nolimits_{q=1}^{N_{\mathrm{GH}}}\frac{\omega_p^{\GH}\omega_q^{\GH}}{\pi}\sum\nolimits_{m=1}^{L}f_{|h_{j,m}^{(v)}|^2}(x\mid {g},x_p+\jj x_q,t_m)\,\prod\nolimits_{\substack{\ell=1\\\ell\ne m}}^{L}(1-F_{|h_{j,\ell}^{(v)}|^2}(x\mid {g},x_p+\jj x_q,t_\ell)).
\end{aligned}}
\label{eq:s2_block_GH_sums}
\end{equation}
\par\vskip1pt\hrule height0.3pt
\setcounter{equation}{\value{eqS2BlockSaved}}
\endgroup
\par\smallskip
\begingroup
\setcounter{eqS2BlockSaved}{\value{equation}}
\setcounter{equation}{\getrefnumber{eq:s2_gp_cf_quadrature}}
\begin{equation}
\sTwoMath{\begin{aligned}
F_{\max,L}^{\epr,\GH}(x\mid\tau)
 &=\sum\nolimits_{p=1}^{N_{\mathrm{GH}}}\sum\nolimits_{q=1}^{N_{\mathrm{GH}}}\frac{{\omega_p^{\GH}\omega_q^{\GH}}}{\pi}
 \bigl[F_{|\widetilde h_{j,\ell}^{(v)}|^2}^{\epr}(x\mid\tau,x_p+\jj x_q)\bigr]^L,\\
\overline F_{\min,L}^{\epr,\GH}(x\mid\tau)
 &=\sum\nolimits_{p=1}^{N_{\mathrm{GH}}}\sum\nolimits_{q=1}^{N_{\mathrm{GH}}}\frac{{\omega_p^{\GH}\omega_q^{\GH}}}{\pi}
 \bigl[1-F_{|\widetilde h_{j,\ell}^{(v)}|^2}^{\epr}(x\mid\tau,x_p+\jj x_q)\bigr]^L,
\\
f_{\max,L}^{\epr,\GH}(x\mid\tau)
 &=\sum\nolimits_{p=1}^{N_{\mathrm{GH}}}\sum\nolimits_{q=1}^{N_{\mathrm{GH}}}\frac{{\omega_p^{\GH}\omega_q^{\GH}}}{\pi}L
 f_{|\widetilde h_{j,\ell}^{(v)}|^2}^{\epr}(x\mid\tau,x_p+\jj x_q)\,\bigl[F_{|\widetilde h_{j,\ell}^{(v)}|^2}^{\epr}(x\mid\tau,x_p+\jj x_q)\bigr]^{L-1},\\
f_{\min,L}^{\epr,\GH}(x\mid\tau)
 &=\sum\nolimits_{p=1}^{N_{\mathrm{GH}}}\sum\nolimits_{q=1}^{N_{\mathrm{GH}}}\frac{{\omega_p^{\GH}\omega_q^{\GH}}}{\pi}L
 f_{|\widetilde h_{j,\ell}^{(v)}|^2}^{\epr}(x\mid\tau,x_p+\jj x_q)\,\bigl[1-F_{|\widetilde h_{j,\ell}^{(v)}|^2}^{\epr}(x\mid\tau,x_p+\jj x_q)\bigr]^{L-1}.
\end{aligned}}
\label{eq:s2_epr_gh_blocks}
\end{equation}
\par\vskip1pt\hrule height0.3pt
\setcounter{equation}{\value{eqS2BlockSaved}}
\endgroup
\end{figure*}

\section{Lugannani--Rice Approximation}
\label{app:elr2}
\subsection{{Approximate CDF}}
\begingroup
{We use the Lugannani--Rice approximation $\widetilde Q_1$ and its PDF~\mbox{\cite{Lugannani1980}}. For $a,b\ge0$, let $z=b^2$, $\lambda=a^2$, and $X\sim\chi'^2_2(\lambda)$.}\par
\begingroup\interlinepenalty=10000
The Marcum $Q$-function is the survival function of $X$, with cumulant generating function (CGF) $K$:
\begin{equation}
\begin{aligned}
&Q_1(a,b)=\Pr(X>z),\\&
K(t)=-\log(1-2t)+\frac{\lambda t}{1-2t},\quad t<\frac12.
\end{aligned}
\label{eq:elr2_cgf}
\end{equation}
\par\endgroup
For $z>0$, the saddlepoint $\widehat t$ satisfies $K'(\widehat t)=z$. Write
\begingroup
\setlength{\abovedisplayskip}{1pt}
\setlength{\belowdisplayskip}{1pt}
\setlength{\abovedisplayshortskip}{1pt}
\setlength{\belowdisplayshortskip}{1pt}
\interdisplaylinepenalty=10000
\begin{align}
d&=\frac{1+\sqrt{1+\lambda z}}{z},\qquad
\widehat t=\frac{1-d}{2},\notag\\
w&=\operatorname{sgn}(\widehat t)
\sqrt{2[\widehat t z-K(\widehat t)]},\qquad
q_{\mathrm{LR}}=\widehat t\sqrt{K_2},
\label{eq:elr2_saddle}\\
K_2&=\frac4{d^2}+\frac{4\lambda}{d^3},\qquad
K_3=\frac{16}{d^3}+\frac{24\lambda}{d^4},
\label{eq:elr2_Kr}
\end{align}
\endgroup
where $K_2=K^{(2)}(\widehat t)$ and $K_3=K^{(3)}(\widehat t)$. With $\Phi$ and $\phi$ denoting the standard normal CDF and PDF, respectively, the approximate CDF and survival function are
\begingroup
\setlength{\abovedisplayskip}{1pt}
\setlength{\belowdisplayskip}{1pt}
\setlength{\abovedisplayshortskip}{1pt}
\setlength{\belowdisplayshortskip}{1pt}
\interdisplaylinepenalty=10000
\begin{equation}
\begin{aligned}
&\widehat F_X(z)=\Pi_{[0,1]}\!\left\{
\Phi(w)+\phi(w)\left(\frac1w-\frac1q_{\mathrm{LR}}\right)\right\},
\\& \widetilde Q_1(a,b)=1-\widehat F_X(b^2).
\end{aligned}
\label{eq:elr2_final}
\end{equation}
\endgroup
\begingroup\emergencystretch=2em
\interlinepenalty=0\clubpenalty=0\widowpenalty=0\displaywidowpenalty=0
Here, $\Pi_{[0,1]}$ clips the CDF to $[0,1]$, with $\widehat F_X(0)=0$. At $z=2+\lambda$, both $w$ and $q_{\mathrm{LR}}$ vanish, but $B(\widehat t)=1/w-1/q_{\mathrm{LR}}$ has a finite limit. Its Taylor expansion about $\widehat t=0$ gives
\begingroup
\predisplaypenalty=0
\setlength{\abovedisplayskip}{1pt}
\setlength{\belowdisplayskip}{1pt}
\setlength{\abovedisplayshortskip}{1pt}
\setlength{\belowdisplayshortskip}{1pt}
\interdisplaylinepenalty=10000
\begin{equation}
\begin{aligned}
&\widehat F_X(z)=\Pi_{[0,1]}\!\left\{
\Phi(w)+\phi(w)B_N(\widehat t)\right\},\\&
B_N(\widehat t)=\sum_{n=0}^{N}b_n\widehat t^{\,n}.
\end{aligned}
\label{eq:lr1_mean_cdf}
\end{equation}
\endgroup
{The continuous extension at zero gives $b_n=B^{(n)}(0)/n!$. With cumulants $\kappa_r=K^{(r)}(0)=2^r(r-1)!+\lambda 2^{r-1}r!$, we obtain}
\begingroup
\setlength{\abovedisplayskip}{1pt}
\setlength{\belowdisplayskip}{1pt}
\setlength{\abovedisplayshortskip}{1pt}
\setlength{\belowdisplayshortskip}{1pt}
\begin{equation}
\revisiongreenformula{
b_0=\frac{\kappa_3}{6\kappa_2^{3/2}},\qquad
b_1=\frac{\kappa_4}{8\kappa_2^{3/2}}
-\frac{5\kappa_3^2}{24\kappa_2^{5/2}}.
}
\end{equation}
\endgroup
{\interlinepenalty=10000
{Higher coefficients follow by expanding $(w/\widehat t)^{-1}$ and $(q_{\mathrm{LR}}/\widehat t)^{-1}$. Use $N=10$ when $|\sqrt{\kappa_2}\widehat t|<0.05$, and the original LR expression otherwise. At the mean, set $w=\widehat t=0$.}
\par}
\par\endgroup
\subsection{{Derivative of the Approximate CDF}}
\setlength{\abovedisplayskip}{1pt}
\setlength{\belowdisplayskip}{1pt}
\setlength{\abovedisplayshortskip}{1pt}
\setlength{\belowdisplayshortskip}{1pt}

Differentiating the approximate CDF with respect to $z$ at fixed $\lambda$ gives the PDF. The saddlepoint equation yields
\begingroup
\begin{equation}
\frac{\mathrm d\widehat t}{\mathrm dz}=\frac1{K_2},\quad
\frac{\mathrm dw}{\mathrm dz}=\frac{\widehat t}{w},\quad
\mbox{$\displaystyle\frac{\mathrm d q_{\mathrm{LR}}}{\mathrm dz}$}
=\frac1{\sqrt{K_2}}+\frac{\widehat tK_3}{2K_2^{3/2}}.
\label{eq:lr1_derivative_steps}
\end{equation}
\endgroup
{Outside the Taylor interval} and where $0<\widehat F_X(z)<1$, differentiation of~\eqref{eq:elr2_final} gives
\begin{equation}
\widehat f_X(z)=\phi(w)\left[
\frac1{\sqrt{K_2}}-\frac{\widehat t}{w^3}
+\frac1{q_{\mathrm{LR}}^2}\left(\frac1{\sqrt{K_2}}+
\frac{\widehat t K_3}{2K_2^{3/2}}\right)\right].
\label{eq:lr1_consistent_pdf}
\end{equation}
The derivative is zero where the CDF is clipped. Otherwise, within the Taylor interval, differentiating~\eqref{eq:lr1_mean_cdf} gives
\begingroup\predisplaypenalty=0
\begin{equation}
\revisiongreenformula{
\widehat f_X(z)=\phi(w)\left[
\frac{\widehat t}{w}\bigl(1-wB_N(\widehat t)\bigr)
+\frac{B_N'(\widehat t)}{K_2}\right].
}
\label{eq:lr1_mean_pdf}
\end{equation}
\endgroup
{At the mean, $\widehat t/w\to1/\sqrt{\kappa_2}$, yielding}
\begin{equation}
\revisiongreenformula{
\widehat f_X(2+\lambda)=\frac{\phi(0)}{\sqrt{\kappa_2}}
\left[1+\frac{\kappa_4}{8\kappa_2^2}
-\frac{5\kappa_3^2}{24\kappa_2^3}\right].
}
\end{equation}

\setlength{\abovedisplayskip}{0.75pt}
\setlength{\belowdisplayskip}{0.75pt}
\setlength{\abovedisplayshortskip}{0.75pt}
\setlength{\belowdisplayshortskip}{0.75pt}
\subsection{\texorpdfstring{\protect{CDFs and PDFs for a Transmit--Receive Port Pair}}{CDFs and PDFs for a Transmit--Receive Port Pair}}
For a conditionally $\CN(\mu,\sigma_{\mathrm c}^2)$ port-pair channel, set $\lambda=2|\mu|^2/\sigma_{\mathrm c}^2$ and $z=2x/\sigma_{\mathrm c}^2$. Its power CDF and PDF are
\begin{equation}
\begin{aligned}
&F_{|h|^2}(x\mid\mu)=\widehat F_X(2x/\sigma_{\mathrm c}^2),\\&
f_{|h|^2}(x\mid\mu)=\frac2{\sigma_{\mathrm c}^2}\widehat f_X(2x/\sigma_{\mathrm c}^2).
\end{aligned}
\label{eq:lr1_power_scaling}
\end{equation}
{The dependence on $\lambda$ is implicit in $\widehat F_X$ and $\widehat f_X$.}
{For the original model, conditioning on $G=g$, $R_j=r$, and $T_\ell=t$ gives variance $\sigma_{\mathrm c}^2=\sigma^2$ and the port-pair CDF and PDF}
\begingroup
\begin{equation}
\begin{aligned}
&F_{|{h_{j,\ell}^{(v)}}|^2}(x\mid {g},r,t)
=\widehat F_X\!\left(\frac{2x}{\sigma^2}\right)
\\[-1pt]&\quad=1-\widetilde Q_1\!\left(
\frac{\sqrt2|\sqrt{\rho_{\mathrm t}\rho_{\mathrm r}}{g}+c_{\mathrm r}r+c_{\mathrm t}t|}{\sigma},
\frac{\sqrt{2x}}{\sigma}\right),\\[-1pt]
&f_{|{h_{j,\ell}^{(v)}}|^2}(x\mid {g},r,t)
=\frac2{\sigma^2}\widehat f_X\!\left(\frac{2x}{\sigma^2}\right).
\end{aligned}
\label{eq:s2_gp_consistent_single_pdf}
\end{equation}
\endgroup
\sTwoPara{{Conditioning the EPR model on $G=g$ and $R_j=r$ gives variance $\sigma_{\mathrm c}^2=1-\rho_{\mathrm t}$ and the conditional CDF and PDF}}
\begingroup
\begin{equation}
\begin{split}
&F_{|\widetilde h_{j,\ell}^{(v)}|^2}^{\epr}(x\mid g,r)
=\widehat F_X\!\left(\frac{2x}{1-\rho_{\mathrm t}}\right)
\\[-1pt]&=1-\widetilde Q_1\!\left(\sqrt{\frac{2\left|\sqrt{\alpha_L}g+\sqrt{\rho_{\mathrm t}-\alpha_L}r\right|^2}{1-\rho_{\mathrm t}}},
\sqrt{\frac{2x}{1-\rho_{\mathrm t}}}\right),\\[-1pt]
&f_{|\widetilde h_{j,\ell}^{(v)}|^2}^{\epr}(x\mid g,r)
=\frac2{1-\rho_{\mathrm t}}\widehat f_X\!\left(\frac{2x}{1-\rho_{\mathrm t}}\right).
\end{split}
\label{eq:lr1_epr_power_cdf_pdf}
\end{equation}
\endgroup

\endgroup

\section{Quadrature Expressions for Coordinated Port Selection}
\label{app:coord_quadrature}
\subsection{Original Model}
\sTwoPara{Let $(x_p,\omega_p^{\GH})_{p=1}^{N_{\mathrm{GH}}}$ be the Gauss--Hermite nodes and weights for $e^{-x^2}$. At each outer point, applying this rule to the real and imaginary parts of $R_j$ gives the block CDFs and PDFs in~\eqref{eq:s2_block_GH_sums}. The superscript GH denotes quadrature evaluation.}\addtocounter{equation}{1}
\begingroup\interlinepenalty=10000
\sTwoPara{Substituting the block functions in~\eqref{eq:s2_block_GH_sums} into~\eqref{eq:s2_original_fS} and~\eqref{eq:s2_original_fI} gives the conditional PDFs of $S$ and $I_v$ {at outer point $n$ in~\mbox{\eqref{eq:s2_link_PDF_GH_sums}}.}}
\begin{equation}
\begin{aligned}
&f_S^{\GH}(s\mid{\bm g_{a,n}^{(u)}},\bm t_{a,n}^{(u)})=\sum\nolimits_{b=1}^{B_{\mathrm t}}\\ &\quad  f_{\max,L_b}^{\GH}(s\mid {g_{a,b,n}^{(u)}},\bm t_{a,b,n}^{(u)})\prod\nolimits_{\substack{c=1\\c\ne b}}^{B_{\mathrm t}}F_{\max,L_c}^{\GH}(s\mid {g_{a,c,n}^{(u)}},\bm t_{a,c,n}^{(u)}),\\[2pt]
&f_{I_v}^{\GH}(x\mid{\bm g_{a,n}^{(v)}},\bm t_{a,n}^{(v)})=\sum\nolimits_{b=1}^{B_{\mathrm t}}\\ &\quad  f_{\min,L_b}^{\GH}(x\mid {g_{a,b,n}^{(v)}},\bm t_{a,b,n}^{(v)})\prod\nolimits_{\substack{c=1\\c\ne b}}^{B_{\mathrm t}}\overline F_{\min,L_c}^{\GH}(x\mid {g_{a,c,n}^{(v)}},\bm t_{a,c,n}^{(v)}).
\end{aligned}
\label{eq:s2_link_PDF_GH_sums}
\end{equation}
\par\endgroup
\begingroup\interlinepenalty=10000
\sTwoPara{For receive block $a$ and outer point $n$, let $(s_h,w_h^s)_{h=1}^{N^s}$ and $(x_i^{(v)},w_i^{x,(v)})_{i=1}^{N^{x,(v)}}$ be transformed Gauss--Legendre nodes and weights on $[0,\infty)$ for $S$ and $I_v$. {Quadrature with the PDFs in~\mbox{\eqref{eq:s2_link_PDF_GH_sums}} approximates the characteristic functions in~\mbox{\eqref{eq:s2_gp_cf_quadrature}}.}}
\begin{equation}
\begin{aligned}
&\varphi_S(\omega\mid{\bm g_{a,n}^{(u)}},\bm t_{a,n}^{(u)})\\ &\approx\sum\nolimits_{h=1}^{N^s}w^s_h e^{\jj\omega s_h} f_S^{\GH}(s_h\mid{\bm g_{a,n}^{(u)}},\bm t_{a,n}^{(u)}),\\[2pt]
&\varphi_v(\omega\mid{\bm g_{a,n}^{(v)}},\bm t_{a,n}^{(v)})\\ &\approx\sum\nolimits_{i=1}^{N^{x,(v)}}w_i^{x,(v)} e^{\jj\omega x_i^{(v)}} f_{I_v}^{\GH}(x_i^{(v)}\mid{\bm g_{a,n}^{(v)}},\bm t_{a,n}^{(v)}).
\end{aligned}
\label{eq:s2_gp_cf_quadrature}
\end{equation}
\endgroup
\subsection{EPR Approximation}
\sTwoPara{{Given $G$ and $R_j$, the $L$ EPR transmit-port powers within a block are independent and identically distributed, with CDF $F$ and PDF $f$ in}~\eqref{eq:lr1_epr_power_cdf_pdf}{. Their maximum CDF and minimum survival function are $F^L$ and $(1-F)^L$. Differentiation gives $LfF^{L-1}$ and $Lf(1-F)^{L-1}$, respectively. Gauss--Hermite averaging over $R_j$ gives the block functions in}~\eqref{eq:s2_epr_gh_blocks}{.}}\addtocounter{equation}{1}
\sTwoPara{{Independence across transmit blocks preserves the product structure in}~\eqref{eq:s2_link_PDF_GH_sums}{. Substitute the EPR block functions, conditioned on $\tau_{a,b,n}^{(v)}$, to obtain $f_S^{\epr,\GH}$ and $f_{I_v}^{\epr,\GH}$ conditioned on $\boldsymbol\tau_{a,n}^{(v)}$. The quadrature in}~\eqref{eq:s2_gp_cf_quadrature} {then gives $\varphi_S^{\epr}$ and $\varphi_v^{\epr}$ for the conditional OP in}~\eqref{eq:s2_gp_epr_conditional_sum}{.}}

\end{document}